\documentclass[11pt,a4paper]{article}
\usepackage[utf8]{inputenc}
\usepackage[T1]{fontenc}
\usepackage[margin=2.5cm]{geometry}
\usepackage{amsmath,amssymb}
\usepackage{cite}
\usepackage[colorlinks=true,linkcolor=blue,citecolor=blue,urlcolor=blue]{hyperref}
\numberwithin{equation}{section}

\newcommand{\cN}{\mathcal{N}}
\newcommand{\bz}{\bar z}
\newcommand{\dd}{\mathrm{d}}
\newcommand{\G}{\Gamma}
\newcommand{\Ph}{\hat\rho}
\newcommand{\half}{\tfrac12}

\newcommand{\D}{\Delta}
\newcommand{\pa}{\partial}
\newcommand{\eps}{\varepsilon}
\newcommand{\tQ}{\widetilde Q}
\begin{document}

\begin{titlepage}
\begin{center}
\vspace*{1cm}
{\LARGE\bf A Flat Limit of $\mathcal{N}=2$ de Sitter Supergravity\\[2mm] and its Asymptotic Symmetries}\\[1.2cm]
{\large Mehmet Ozkan and Mustafa Salih Z\"o\u{g}}\\[6mm]
{\it Department of Physics, Istanbul Technical University,\\ Maslak 34469 Istanbul, T\"urkiye}\\[4mm]
email: {\tt ozkanmehm@itu.edu.tr, zog@itu.edu.tr}\\[1.4cm]
{\bf Abstract}
\end{center}
\begin{quote}
We study a flat limit of $\cN=2$ de Sitter supergravity and its asymptotic symmetries at null infinity. We show that the $\cN=2$ de Sitter superalgebra contains a real subalgebra that consists of the Lorentz generators and a single Majorana supercharge, and that its contraction with respect to this subalgebra is a superalgebra in which that supercharge squares to Lorentz transformations. The limit exists at the level of the Lagrangian, once a topological term and a total derivative of the known de Sitter action are discarded, and yields a locally supersymmetric theory in flat space. The same theory arises as a flat limit of twisted $\cN=2$ anti-de Sitter supergravity, and the two parents are members of a single family of Lagrangians that is polynomial in the cosmological constant. We present boundary conditions at null infinity for which the residual symmetries have field-dependent parameters, and we show that, for boundary configurations with vanishing curvature, their adjusted bracket closes on the magnetic super-BMS$_4$ algebra. In this algebra, the supercharges square to superrotations rather than to supertranslations. We then compute the surface charges from the first-order Lagrangian. For smooth parameters they are finite, the bosonic charges coincide with the standard BMS charges, and on the Schwarzschild background the brackets of the supercharges that we have computed agree with the algebra without any extension. On general non-radiative backgrounds, the variations of the supercharges under the global supersymmetries produce the BMS charges together with their dual, or magnetic, counterparts in a self-dual combination. Finally, we show that the supercharge that squares to Lorentz transformations cannot act non-trivially on a positive-definite Hilbert space, which is the flat space remnant of the well-known obstruction to unitary supersymmetry in de Sitter space.
\end{quote}
\vfill
\today
\end{titlepage}

\tableofcontents
\newpage

\section{Introduction}

Supersymmetry and a positive cosmological constant are notoriously difficult to reconcile. Since de Sitter space has no globally timelike Killing vector, there is no conserved energy with a definite sign, and no supercharge can square to a positive Hamiltonian. As a result, the de Sitter superalgebras do not admit unitary representations \cite{Pilch:1984aw,Lukierski:1984it}. Furthermore, since a spinor of the de Sitter group cannot satisfy a Majorana condition, the supercharges necessarily come in pairs, and the de Sitter superalgebras exist only for an even number of supersymmetries. A locally supersymmetric theory nevertheless exists. The $\cN=2$ de Sitter supergravity was proposed in \cite{Pilch:1984aw}, where it was shown that the price to pay is a graviphoton with the wrong sign of the kinetic term, and its unique and complete action, including the quartic fermion terms, was recently constructed in \cite{Boulanger:2026}. The superalgebras of this kind, in which the internal metric that appears in the anticommutator of the supercharges is indefinite, are also the ones that arise in the type II$^*$ theories of \cite{Hull:1998vg}, and we will refer to them as twisted. This notion should not be confused with the topological twist of a supersymmetric theory. A unitary alternative is provided by supergravity with spontaneously broken supersymmetry \cite{Bergshoeff:2015tra}, in which the de Sitter vacuum has no supercharges at all. Thus, the theory of \cite{Pilch:1984aw,Boulanger:2026} is the form that unbroken supersymmetry takes in the presence of a positive cosmological constant, and it is natural to ask what remains of it when the cosmological constant is sent to zero.

The answer cannot be a standard supergravity in flat space. In the latter, the supercharges square to the translations, and the energy is bounded from below, whereas the de Sitter superalgebra has no such bound for any value of the cosmological constant. In fact, the flat limit of a superalgebra is in general not unique, since the supercharges can be rescaled in different ways. In three dimensions, the inequivalent flat limits of extended anti-de Sitter (AdS) supergravity were shown to give rise to different supergravity theories with different asymptotic symmetry algebras \cite{Lodato:2016alv}. As we will show, the $\cN=2$ de Sitter superalgebra contains a real subalgebra that consists of the Lorentz generators and a single Majorana supercharge $Q_+$, which is the $\cN=1$ superalgebra of three-dimensional de Sitter space, and it admits a flat limit in which this subalgebra is kept intact. In the resulting superalgebra, $Q_+$ squares to Lorentz transformations, while the translations, the second supercharge $Q_-$ and the R-symmetry generator form an abelian ideal.

A natural place to look for the consequences of such a superalgebra is null infinity. The asymptotic symmetries of four-dimensional asymptotically flat spacetimes form the infinite-dimensional Bondi-van der Burg-Metzner-Sachs (BMS) group \cite{Bondi:1962px,Sachs:1962wk,Sachs:1962zza}, which extends the Poincar\'e group by supertranslations and, in its local form, by superrotations \cite{Barnich:2009se,Barnich:2010eb,Barnich:2011mi}. This symmetry plays an essential role in flat space holography, where it constrains the gravitational S-matrix \cite{Strominger:2013jfa}, and it is isomorphic to the conformal Carroll algebra in three dimensions \cite{Duval:2014uva}, so that the putative dual theory at null infinity is a conformal Carrollian field theory \cite{Donnay:2022aba,Bagchi:2022emh}. In the standard supergravities, the supercharges of the supersymmetric extensions of the BMS$_4$ algebra square to translations, or to supertranslations when there are infinitely many of them \cite{Awada:1985by,Avery:2015iix,Fotopoulos:2020bqj,Henneaux:2020ekh,Fuentealba:2020aax,Fuentealba:2021xhn}, as dictated by the super-Poincar\'e algebra, and the analogous structure in three dimensions was obtained together with its surface charges in \cite{Barnich:2014cwa}. From the Carrollian side, however, a second possibility is known. In \cite{Ozkan:2026twisted}, it was shown that the three-dimensional $\cN=2$ magnetic Carroll superalgebra of \cite{Zorba:2024jxb}, in which the supercharges square to spatial translations rather than to the Hamiltonian, follows from a twisted $\cN=2$ Poincar\'e superalgebra with $SO(1,1)$ R-symmetry, and that its conformal extension lifts to an infinite-dimensional algebra. This algebra coincides with the Type I-I magnetic super-BMS$_4$ algebra in the classification of \cite{Zheng:2025}, and field theories with twisted Carroll supersymmetry were further studied in \cite{Ergec:2026}. Since the spatial translations of the three-dimensional Carroll algebra are Lorentz transformations of the four-dimensional bulk, its supercharges square to superrotations rather than to supertranslations. A supersymmetric extension of the BMS algebra with this property was also obtained in \cite{Prabhu:2021bod} from the twistors at null infinity, for the complex self-dual BMS vector fields. In that construction, which is intrinsic to null infinity, the anticommutator of the odd generators produces all the BMS vector fields including the Lorentz transformations. What has been missing is a supergravity theory in the bulk from which such an algebra follows, for the real BMS algebra. Such a theory cannot be unitary, since a supercharge that squares to a Lorentz transformation is not allowed by the Haag-{\L}opusza\'nski-Sohnius theorem \cite{Haag:1974qh} for the symmetries of a unitary S-matrix.

In this paper, we show that this flat limit of $\cN=2$ de Sitter supergravity is precisely the missing theory. We construct the limit at the level of the superalgebra, of the Lagrangian and of the supersymmetry transformation rules, and we study the asymptotic symmetries and the surface charges of the resulting theory at null infinity. For the explicit construction, it is convenient to start from the twisted $\cN=2$ AdS$_4$ superalgebra with $SO(1,1)$ R-symmetry, which is related to the de Sitter superalgebra by the continuation of the radius to imaginary values and which has real structure constants for Majorana supercharges. Both superalgebras contain the subalgebra $\{M_{\mu\nu},Q_+\}$, and their In\"on\"u-Wigner contractions with respect to it are identical. The real subalgebra exists precisely because of the twist. For the standard $\cN=2$ AdS$_4$ superalgebra, the corresponding combination of supercharges closes on translations, and this limit does not exist. The contracted superalgebra is the four-dimensional form of the finite-dimensional conformal magnetic Carroll superalgebra of \cite{Ozkan:2026twisted}.

Our first result is the supergravity theory that gauges the contracted superalgebra. We show that the two parents are the members with negative and positive values of a parameter $\eps$ of a single family of Lagrangians that is polynomial in $\eps$, and that the flat theory is its value at $\eps=0$. For $\eps<0$, this family coincides with the complete action of \cite{Boulanger:2026} up to a topological term and a total derivative, and for $\eps>0$ it is the twisted $\cN=2$ AdS$_4$ supergravity, which is related to the standard gauged $\cN=2$ supergravity by a continuation of one gravitino and of the graviphoton. In the flat limit, the divergent contributions of the two gravitino kinetic terms cancel only for the twisted real form. The resulting theory has an off-diagonal gravitino kinetic term, a mass-like term for one of the gravitini in the absence of a cosmological constant, and a Maxwell term with the wrong sign.

Our second result concerns the asymptotic symmetries. We present boundary conditions at null infinity that include the superrotated vacua, and we determine the residual symmetries that preserve them. As in the three-dimensional case \cite{Barnich:2014cwa}, the parameters of the residual supersymmetries depend on the fields, and the algebra of the residual symmetries is obtained from an adjusted bracket that takes this dependence into account. We show that, on boundary configurations with vanishing curvature, which include the vacuum and all configurations that are obtained from it by the residual symmetries, the adjusted bracket closes for all pairs of generators with field-independent structure functions, and that it is precisely the magnetic super-BMS$_4$ algebra. The supercharges $G_r$ that descend from $Q_+$ obey $\{G_r,G_s\}=L_{r+s}$, where $L_n$ are the generators of superrotations, and their brackets with the supercharges $N_{k,s}$ that descend from $Q_-$ give the supertranslations.

Our third result is the computation of the surface charges by means of the covariant phase space method applied to the first-order Lagrangian, on non-radiative backgrounds and to first order in the fermions. The parameter of the second supersymmetry grows linearly with the radial coordinate, which could lead to divergent charges. We show that the divergent terms cancel, so that the charges have a finite limit at null infinity for smooth parameters. In the purely bosonic sector, they coincide with the BMS charges of \cite{Barnich:2011mi}. On the Schwarzschild background, the brackets of the supercharges reproduce the charges of the corresponding commutators without any extension. On a general non-radiative background, the brackets of the supercharges contain additional terms, and we show that, for the global supersymmetries, these are precisely the dual BMS charges \cite{Godazgar:2018qpq,Godazgar:2018dvh}, which enter in the self-dual combination $Q+i\tQ$. Since one of the supercharges is not integrable in the directions that mix bosonic and fermionic variations, this is a statement about the variations of the charges and not yet about a charge algebra. This is the analogue for the BMS charges of the proposal of \cite{Argurio:2008zt} that the dual momenta have to appear in the supersymmetry algebra.

The flat theory is not unitary, and it is important to state this property clearly. We show that the supercharge $Q_+$ cannot act non-trivially on a positive-definite Hilbert space, by the same argument that excludes unitary representations of the de Sitter superalgebras. From this perspective, the absence of a positive energy bound is not a defect of a particular model. It is inherited from the de Sitter parent together with its negative-norm states, and the supercharge that squares to Lorentz transformations rather than to the energy is what remains of de Sitter supersymmetry in flat space. We emphasize that the algebra that we obtain lives at null infinity of the flat theory, and we make no statement about the boundary of de Sitter space. We discuss these points in Section \ref{sec:algebra}.

This paper is organized as follows. In Section \ref{sec:algebra}, we present the twisted $\cN=2$ AdS$_4$ superalgebra, its flat limit and its relation to the de Sitter superalgebra, we show that $Q_+$ must act trivially in any unitary representation, and we introduce the basis that is adapted to null infinity. In Section \ref{sec:sugra}, we present the flat theory, its field equations and its local supersymmetry, and we derive it from its two parents. In Section \ref{sec:asymptotic}, we give the boundary conditions, determine the residual symmetries and establish their algebra. In Section \ref{sec:charges}, we compute the surface charges and their brackets. We present our conclusions in Section \ref{sec:conclusions}. Our conventions and the dictionary between the two bases of the superalgebra are given in Appendix \ref{app:conventions}. In Appendix \ref{app:radiative}, we present a family of radiative solutions, and in Appendix \ref{app:bondi} we give the Bondi frame and the subleading terms of the supersymmetry parameters.

\section{Twisted $\cN=2$ Superalgebra and its Flat Limit}\label{sec:algebra}

In this section, we present the superalgebras that underlie our construction. Since the de Sitter superalgebra does not have real structure constants when its two supercharges $Q^i$ are taken to be Majorana spinors, it is convenient to start with the twisted $\cN=2$ AdS$_4$ superalgebra and to take its flat limit with respect to a subalgebra that contains half of the supercharges. We then show that the de Sitter superalgebra is obtained by a continuation of the radius and that it has the same limit, and we rewrite the contracted superalgebra in a basis that is adapted to null infinity.

\subsection{Twisted AdS$_4$ Superalgebra}

The twisted $\cN=2$ AdS$_4$ superalgebra is generated by the Lorentz generators $M_{\mu\nu}$, the translations $P_\mu$, two Majorana supercharges $Q^i$ with $i=1,2$, and the generator $R_{\rm AdS}$ of the R-symmetry. The bosonic part is given by
\begin{align}
[M_{\mu\nu},M_{\rho\sigma}]&=4\eta_{[\mu[\rho}M_{\sigma]\nu]}\,,&
[P_\mu,M_{\nu\rho}]&=2\eta_{\mu[\nu}P_{\rho]}\,,&
[P_\mu,P_\nu]&=\frac{1}{4\ell^2}M_{\mu\nu}\,,\label{AdSbos}
\end{align}
where $\ell$ is related to the AdS radius $L$ by $L=2\ell$. The fermionic part reads
\begin{align}
\{Q^i,\bar Q^j\}&=\eta^{ij}\Big(-\half\G^\mu P_\mu-\frac{1}{8\ell}\G^{\mu\nu}M_{\mu\nu}\Big)+\frac{1}{4\ell}\epsilon^{ij}R_{\rm AdS}\,,\nonumber\\
[P_\mu,Q^i]&=\frac{1}{4\ell}\G_\mu Q^i\,,\qquad [M_{\mu\nu},Q^i]=-\half\G_{\mu\nu}Q^i\,,\qquad [R_{\rm AdS},Q^i]=\epsilon^{ij}\eta_{jk}Q^k\,,\label{AdSferm}
\end{align}
where $\epsilon^{12}=1$ and the internal metric is
\begin{equation}
\eta^{ij}={\rm diag}(1,-1)\,.\label{eta}
\end{equation}
The Jacobi identities fix the coefficient of $R_{\rm AdS}$ in the anticommutator. With the indefinite internal metric \eqref{eta}, the generator $R_{\rm AdS}$ acts on the supercharges as a boost, so that the R-symmetry group is $SO(1,1)$. The standard $\cN=2$ AdS$_4$ superalgebra $\mathfrak{osp}(2|4)$ is obtained by replacing $\eta^{ij}$ with $\delta^{ij}$ and by reversing the sign of the term with $R_{\rm AdS}$ in the anticommutator, which is required by the Jacobi identities, and in that case the R-symmetry group is $SO(2)$. At the level of the complexified algebras, the two are related by $Q^2\to iQ^2$ and $R_{\rm AdS}\to iR_{\rm AdS}$, but they are different real forms. The flat limit of \eqref{AdSbos} and \eqref{AdSferm} with both supercharges rescaled in the same way gives the twisted $\cN=2$ Poincar\'e superalgebra, whose three-dimensional counterpart is the starting point of \cite{Ozkan:2026twisted}. Here, we are interested in a different limit.

\subsection{Flat Limit}

The limit that we consider relies on the following observation. The combination $Q^1+i\G_5Q^2$ is a Majorana spinor, since $i\G_5$ is real in a Majorana representation, and its anticommutator with itself does not contain the translations. Indeed, using $\G_5\G^\mu\G_5=-\G^\mu$ and $\G_5\G^{\mu\nu}\G_5=\G^{\mu\nu}$, the contributions of $Q^1$ and $Q^2$ to the coefficient of $P_\mu$ cancel for the internal metric \eqref{eta}, while their contributions to the coefficient of $M_{\mu\nu}$ add up. Consequently, the Lorentz generators and this combination of supercharges form a real subalgebra of the twisted AdS$_4$ superalgebra. For the standard real form, the opposite happens. The contributions to the coefficient of $M_{\mu\nu}$ cancel, and the same combination closes on the translations.

Motivated by this observation, we introduce the supercharges
\begin{equation}
Q_+=\sqrt{\frac{\ell}{2}}\,\big(Q^1+i\G_5Q^2\big)\,,\qquad Q_-=\frac{1}{\sqrt{2\ell}}\,\big(Q^1-i\G_5Q^2\big)\,,\label{Qpm}
\end{equation}
and we rescale the R-symmetry generator as
\begin{equation}
R=\frac{1}{\ell}R_{\rm AdS}\,.\label{Rresc}
\end{equation}
In this basis, the structure constants depend on $\ell$ only through the combination
\begin{equation}
\eps=\frac{1}{\ell^2}\,,
\end{equation}
and they are polynomial in $\eps$. The brackets that depend on $\eps$ are given by
\begin{align}
[P_\mu,P_\nu]&=\frac{\eps}{4}M_{\mu\nu}\,,&\{Q_-,\bar Q_-\}&=-\frac{\eps}{8}\G^{\mu\nu}M_{\mu\nu}\,,\nonumber\\
[P_\mu,Q_-]&=\frac{\eps}{4}\G_\mu Q_+\,,&[R,Q_-]&=i\eps\,\G_5Q_+\,.\label{epsbrackets}
\end{align}
Taking $\eps\to0$, the bosonic part becomes the Poincar\'e algebra together with the generator $R$, which commutes with $M_{\mu\nu}$ and $P_\mu$, and the fermionic part is given by
\begin{align}
\{Q_+,\bar Q_+\}&=-\frac18\G^{\mu\nu}M_{\mu\nu}\,,&\{Q_+,\bar Q_-\}&=-\half\G^\mu P_\mu-\frac{i}{4}\G_5R\,,&\{Q_-,\bar Q_-\}&=0\,,\nonumber\\
[P_\mu,Q_+]&=\frac14\G_\mu Q_-\,,&[P_\mu,Q_-]&=0\,,&[M_{\mu\nu},Q_\pm]&=-\half\G_{\mu\nu}Q_\pm\,,\nonumber\\
[R,Q_+]&=-i\G_5Q_-\,,&[R,Q_-]&=0\,.\label{flatalgebra}
\end{align}
Since every bracket has a finite limit, the Jacobi identities are satisfied.

The contracted superalgebra \eqref{flatalgebra} has several noteworthy properties. First, the supercharge $Q_+$ squares to the Lorentz generators, and the generators $\{M_{\mu\nu},Q_+\}$ form the superalgebra $\mathfrak{osp}(1|2;\mathbb{C})$ viewed as a real superalgebra, which is also the $\cN=1$ superalgebra of three-dimensional de Sitter space. The limit $\eps\to0$ is the In\"on\"u-Wigner contraction \cite{Inonu:1953sp} of the twisted AdS$_4$ superalgebra with respect to this subalgebra, since by \eqref{epsbrackets} every term that is proportional to $\eps$ is a bracket of two generators of the complement that closes on the subalgebra. Second, the generators $\{P_\mu,Q_-,R\}$ form an abelian ideal, and they transform into each other under $Q_+$. In particular, the translations do not commute with $Q_+$. Third, the bosonic part is the direct sum of the Poincar\'e algebra and the abelian algebra generated by $R$, and there is no dimensionful parameter. This is consistent since $Q_+$ is dimensionless, while $Q_-$ and $R$ have the dimension of a mass. Although the generators are those of an $\cN=2$ extension of the Poincar\'e algebra, \eqref{flatalgebra} is not a super-Poincar\'e algebra in the usual sense, and we will simply refer to it as the contracted superalgebra.

Finally, the contracted superalgebra evades the Haag-{\L}opusza\'nski-Sohnius theorem \cite{Haag:1974qh}, according to which the anticommutator of two supercharges in a theory with a unitary S-matrix and massive particles closes on the translations and on central charges. In fact, the supercharge $Q_+$ cannot act non-trivially on a Hilbert space with a positive-definite inner product. To see this, we recall that $Q_+$ is a Majorana spinor, so that its components $Q_{+\alpha}$ are hermitian in a Majorana representation. The first equation in \eqref{flatalgebra} reads
\begin{equation}
\{Q_{+\alpha},Q_{+\beta}\}=-\frac18\big(\G^{\mu\nu}C^{-1}\big)_{\alpha\beta}M_{\mu\nu}\,,
\end{equation}
and in such a representation the charge conjugation matrix is proportional to $\G^0$, so that the matrices $\G^{\mu\nu}C^{-1}$ are symmetric and satisfy ${\rm tr}\big(\G^{\mu\nu}C^{-1}\big)=0$. Note that the chiral representation of Appendix \ref{app:conventions} is not of this type, since the components of $Q_+$ are not hermitian there. Taking the trace, we obtain
\begin{equation}
\sum_\alpha\big(Q_{+\alpha}\big)^2=0\,,\label{nogo}
\end{equation}
which implies $Q_{+\alpha}=0$ on a positive-definite Hilbert space. This is the argument that excludes unitary representations of the de Sitter superalgebras \cite{Pilch:1984aw,Lukierski:1984it}, and it applies here since $\{M_{\mu\nu},Q_+\}$ is the superalgebra of three-dimensional de Sitter space. The same argument applies to the three-dimensional magnetic Carroll superalgebra of \cite{Ozkan:2026twisted}, in which a Majorana supercharge squares to $\gamma^iP_i$ with traceless $\gamma^i$, so that the spatial momentum has to vanish on a positive-definite Hilbert space. Since the real supercharge that closes on the Lorentz generators alone exists only for the indefinite internal metric \eqref{eta}, the absence of unitarity is a property of the algebra itself, and a unitary supergravity in flat space, in which the internal metric is positive definite, cannot realize it.

\subsection{De Sitter Superalgebra}

The family of superalgebras defined by \eqref{epsbrackets} and \eqref{flatalgebra} satisfies the Jacobi identities for any real value of $\eps$, and its structure constants are real when $Q_\pm$ are Majorana spinors. For $\eps>0$, it is the twisted AdS$_4$ superalgebra of the previous subsection. For $\eps<0$, the bosonic part is $\mathfrak{so}(4,1)\oplus\mathfrak{u}(1)$, and the family describes the $\cN=2$ de Sitter superalgebra of \cite{Pilch:1984aw}. This can be seen by continuing $\ell\to i\ell$ in \eqref{AdSbos} and \eqref{AdSferm}. After the continuation, the structure constants are no longer real for Majorana supercharges $Q^i$, and the reality condition pairs the two supercharges with each other. The combinations \eqref{Qpm} with $\ell\to i\ell$ are nevertheless Majorana spinors, and in terms of them the algebra takes the form \eqref{epsbrackets} with $\eps<0$. The adjoint action of $R$ on the supercharges has the eigenvalues $\pm\sqrt{\eps}$, which are real for the twisted AdS$_4$ superalgebra and imaginary for the de Sitter superalgebra, so that the R-symmetry group is non-compact in the former case and compact in the latter.

Note that the subalgebra $\{M_{\mu\nu},Q_+\}$ does not depend on $\eps$. Thus, it is a real subalgebra of the de Sitter superalgebra as well, and the contraction of the de Sitter superalgebra with respect to it is not merely isomorphic but identical to \eqref{flatalgebra}. The contracted superalgebra is therefore the common flat limit of the twisted AdS$_4$ and of the de Sitter superalgebras. This has a simple geometric interpretation. The Lorentz group is the stabilizer of a point in both spaces, and it is also the isometry group of the three-dimensional de Sitter slices of both.

The de Sitter superalgebra also explains the origin of the property \eqref{nogo}. In de Sitter space, there is no globally timelike Killing vector, so that there is no conserved energy with a definite sign, and a supercharge cannot square to a positive Hamiltonian. Unbroken supersymmetry with a positive cosmological constant is therefore necessarily of the type that we have encountered, and the price to pay is the presence of negative-norm states, as has been known since \cite{Pilch:1984aw}. From this perspective, the fact that $Q_+$ squares to Lorentz transformations rather than to the energy is not an additional pathology. It is the flat space remnant of de Sitter supersymmetry, since it is the subalgebra $\{M_{\mu\nu},Q_+\}$, rather than a super-Poincar\'e algebra, that survives the limit. We emphasize that this does not render the flat theory unitary. In flat space, a timelike Killing vector and the Bondi energy exist, and the negative-norm states are present, as we will see in Section \ref{sec:sugra}. What the de Sitter origin provides is the reason for their presence. We also note that supergravity with spontaneously broken supersymmetry \cite{Bergshoeff:2015tra}, which describes a unitary theory with a positive cosmological constant, has no supercharges in its vacuum and is not related to the theory considered here.

\subsection{Null Infinity Basis}

In order to make contact with the BMS$_4$ algebra, we rewrite the contracted superalgebra in a basis in which the Lorentz algebra is realized as the global conformal algebra of the celestial sphere. We denote the boosts by $B_a=M_{a0}$, the rotations by $J_a$ with $M_{ab}=-\epsilon_{abc}J^c$, and we set $H=P_0$, where $a,b,\ldots=1,2,3$. In terms of $K_a=B_a-iJ_a$ and $\bar K_a=B_a+iJ_a$, we define
\begin{align}
L_0&=\half K_3\,,& L_{1}&=-\half(K_1+iK_2)\,,& L_{-1}&=\half(K_1-iK_2)\,,\nonumber\\
\bar L_0&=\half\bar K_3\,,&\bar L_{1}&=-\half(\bar K_1-i\bar K_2)\,,&\bar L_{-1}&=\half(\bar K_1+i\bar K_2)\,,\label{Ldef}
\end{align}
and we arrange the translations as
\begin{equation}
M_{\frac12,\frac12}=H+P_3\,,\qquad M_{\frac12,-\frac12}=P_1+iP_2\,,\qquad M_{-\frac12,\frac12}=P_1-iP_2\,,\qquad M_{-\frac12,-\frac12}=H-P_3\,.\label{Mdef}
\end{equation}
These generators satisfy
\begin{align}
[L_n,L_m]&=(n-m)L_{n+m}\,,&[\bar L_n,\bar L_m]&=(n-m)\bar L_{n+m}\,,&[L_n,\bar L_m]&=0\,,\nonumber\\
[L_n,M_{r,s}]&=\big(\tfrac n2-r\big)M_{n+r,s}\,,&[\bar L_n,M_{r,s}]&=\big(\tfrac n2-s\big)M_{r,n+s}\,,&[M_{r,s},M_{p,q}]&=0\,,\label{bmswedge}
\end{align}
with $n,m=0,\pm1$ and $r,s=\pm\half$, which is the global part of the BMS$_4$ algebra. The fermionic generators are the chiral components of $Q_\pm$. The right-handed components of $Q_+$ give $G_r$, its left-handed components give $\bar G_s$, the left-handed components of $Q_-$ give $N_{0,s}$ and its right-handed components give $\bar N_{0,r}$, with $r,s=\pm\half$. We also set $R_{0,0}=-iR$. The precise definitions are given in Appendix \ref{app:conventions}. In this basis, the contracted superalgebra \eqref{flatalgebra} takes the form
\begin{align}
\{G_r,G_s\}&=L_{r+s}\,,&\{\bar G_r,\bar G_s\}&=\bar L_{r+s}\,,\nonumber\\
[L_n,G_r]&=\big(\tfrac n2-r\big)G_{n+r}\,,&[\bar L_n,\bar G_r]&=\big(\tfrac n2-r\big)\bar G_{n+r}\,,\nonumber\\
[L_n,\bar N_{0,r}]&=\big(\tfrac n2-r\big)\bar N_{0,n+r}\,,&[\bar L_n,N_{0,r}]&=\big(\tfrac n2-r\big)N_{0,n+r}\,,\nonumber\\
\{G_r,N_{0,s}\}&=M_{r,s}\,,&\{\bar G_s,\bar N_{0,r}\}&=M_{r,s}\,,\nonumber\\
[M_{r,s},G_p]&=\half(r-p)\,\delta_{r+p,0}\,N_{0,s}\,,&[M_{r,s},\bar G_p]&=\half(s-p)\,\delta_{s+p,0}\,\bar N_{0,r}\,,\nonumber\\
\{G_r,\bar N_{0,s}\}&=\half(r-s)R_{0,0}\,,&\{\bar G_r,N_{0,s}\}&=-\half(r-s)R_{0,0}\,,\nonumber\\
[R_{0,0},G_r]&=-\bar N_{0,r}\,,&[R_{0,0},\bar G_s]&=N_{0,s}\,,\label{wedge}
\end{align}
with all other brackets vanishing. The first line shows that $G_r$ and $\bar G_r$ are the supercharges of two copies of the global $\cN=1$ superconformal algebra of the celestial sphere, and that they square to the Lorentz generators, which have no definite sign, in accordance with \eqref{nogo}. The supercharges $N_{0,s}$ and $\bar N_{0,r}$ are nilpotent, and together with $G_r$ and $\bar G_s$ they give the translations. This is the finite-dimensional conformal magnetic Carroll superalgebra of \cite{Ozkan:2026twisted} in four-dimensional language, where the generators $L_{\pm1}$ and $\bar L_{\pm1}$ are the spatial translations and the special conformal transformations of the three-dimensional Carroll geometry, while $M_{r,s}$ contain the Carroll Hamiltonian, the Carroll boosts and the temporal special conformal transformation.

\section{Twisted $\cN=2$ Supergravity in Flat Space}\label{sec:sugra}

In this section, we present the supergravity theory that is based on the contracted superalgebra \eqref{flatalgebra}. Since this superalgebra is a flat limit of the $\cN=2$ de Sitter superalgebra, the theory that we are after is the corresponding flat limit of $\cN=2$ de Sitter supergravity, whose complete action was given in \cite{Boulanger:2026}, following \cite{Pilch:1984aw}. That action is written in terms of a single Dirac gravitino, with a Maxwell term of second order, and its flat limit is not manifest in these variables. For our purposes, a different basis is more useful. The limit that we consider treats the two Majorana gravitini $\Psi_+$ and $\Psi_-$ that are associated with $Q_+$ and $Q_-$ differently, and the asymptotic analysis of the following sections requires the fields to be organized as a gauge field of the contracted superalgebra, in a first-order form. Therefore, we present the theory directly in this basis. We first give its Lagrangian, field equations and supersymmetry transformation rules. We then show that it is the value at vanishing cosmological constant of a family of Lagrangians which, for a positive cosmological constant, is identical to the action of \cite{Boulanger:2026} up to the Euler density and a total derivative, and which, for a negative cosmological constant, is the twisted version of the theory that is obtained from the $\cN=2$ supergravity of \cite{Ferrara:1976fu} by gauging its internal symmetry \cite{Freedman:1976aw}.

\subsection{Lagrangian and Local Supersymmetry}

We associate a gauge field with each generator of the contracted superalgebra as follows
\begin{equation}
\mathcal{A}=\half\omega^{ab}M_{ab}+e^aP_a+A\,R+\bar\Psi_+Q_++\bar\Psi_-Q_-\,,\label{gaugefield}
\end{equation}
where $e^a$ is the vierbein, $\omega^{ab}$ is the spin connection, $A$ is the graviphoton and $\Psi_\pm$ are two Majorana gravitini. From now on, $a,b,\ldots=0,\ldots,3$ are flat Lorentz indices. The curvature $\mathcal{F}=\dd\mathcal{A}+\mathcal{A}\wedge\mathcal{A}$ has the components
\begin{align}
\hat R^{ab}&=R^{ab}(\omega)-\frac18\bar\Psi_+\G^{ab}\Psi_+\,,&\hat R^a&=De^a-\frac14\big(\bar\Psi_+\G^a\Psi_-+\bar\Psi_-\G^a\Psi_+\big)\,,\nonumber\\
\hat F&=\dd A-\frac i4\bar\Psi_+\G_5\Psi_-\,,&\Ph_+&=D\Psi_+\,,\nonumber\\
\Ph_-&=D\Psi_--\frac14e^a\G_a\Psi_+-iA\,\G_5\Psi_+\,,\label{curvatures}
\end{align}
where $R^{ab}(\omega)=\dd\omega^{ab}+\omega^a{}_c\wedge\omega^{cb}$ and $D\Psi_\pm=\dd\Psi_\pm+\frac14\omega^{ab}\G_{ab}\Psi_\pm$. The wedge product of forms is understood in what follows. The structure of \eqref{curvatures} reflects that of the superalgebra. The bilinear of the gravitino $\Psi_+$ appears in the curvature of the spin connection, while the curvatures of the vierbein and of the graviphoton contain the bilinears that mix $\Psi_+$ and $\Psi_-$. Moreover, the curvature of $\Psi_-$ contains the vierbein and the graviphoton without derivatives, as a consequence of the fact that $P_\mu$ and $R$ map $Q_+$ to $Q_-$.

The Lagrangian four-form is given by
\begin{align}
\mathcal{L}&=\frac14\epsilon_{abcd}R^{ab}(\omega)e^ce^d+\frac i2\big(\bar\Psi_+\G_a\G_5\Ph_-+\bar\Psi_-\G_a\G_5\Ph_+\big)e^a\nonumber\\
&\quad+4\tilde F^{ab}\hat F e^ce^d\epsilon_{abcd}-\frac13\tilde F^{ef}\tilde F_{ef}\,\epsilon_{abcd}e^ae^be^ce^d+2\hat F\,\bar\Psi_+\Psi_-+\frac i4\bar\Psi_+\G_5\Psi_-\,\bar\Psi_+\Psi_-\,.\label{Lagrangian}
\end{align}
Here, the independent fields are $e^a$, $\omega^{ab}$, $A$, $\Psi_\pm$ and the auxiliary zero-forms $\tilde F^{ab}$. Note that the first term contains the Lorentz curvature $R^{ab}(\omega)$ and not $\hat R^{ab}$. The field equation of $\tilde F^{ab}$ implies
\begin{equation}
\hat F=\tilde F_{ab}e^ae^b\,,\label{Faux}
\end{equation}
and the field equation of the spin connection is the supertorsion constraint
\begin{equation}
\hat R^a=0\,.\label{torsion}
\end{equation}
With ${}^*\tilde F_{ab}=\half\epsilon_{abcd}\tilde F^{cd}$ and $\star\hat F={}^*\tilde F_{ab}e^ae^b$, the remaining field equations read
\begin{align}
0&=\half\epsilon_{abcd}e^b\hat R^{cd}-\frac i2\big(\bar\Psi_+\G_a\G_5\Ph_-+\bar\Psi_-\G_a\G_5\Ph_+\big)+16\,{}^*\tilde F_{ab}e^b\hat F-\frac43\tilde F_{ef}\tilde F^{ef}\epsilon_{abcd}e^be^ce^d\,,\nonumber\\
0&=\G_ae^a\Ph_+-2\big(\star\hat F+i\G_5\hat F\big)\Psi_+\,,\nonumber\\
0&=\G_ae^a\Ph_-+2\big(\star\hat F+i\G_5\hat F\big)\Psi_-\,,\nonumber\\
0&=\dd\star\hat F+\frac14\big(\bar\Psi_-\Ph_+-\bar\Psi_+\Ph_-\big)\,.\label{fieldeqs}
\end{align}
The gravitino kinetic term is off-diagonal in $(\Psi_+,\Psi_-)$, in line with the indefinite internal metric of the parent superalgebra, and the term $\bar\Psi_+\G_a\G_5\,e^b\G_b\Psi_+e^a$ that is contained in $\bar\Psi_+\G_a\G_5\Ph_-e^a$ is a mass-like term for $\Psi_+$ although the cosmological constant vanishes. As a result, the equation for $\Psi_+$ in \eqref{fieldeqs} is that of a massless gravitino, while $\Psi_+$ acts as a source in the equation for $\Psi_-$.

In the 1.5-order formalism, that is, with $\omega^{ab}$ and $\tilde F^{ab}$ determined by \eqref{torsion} and \eqref{Faux}, the Lagrangian \eqref{Lagrangian} is invariant up to a total derivative under the local supersymmetry transformations
\begin{align}
\delta e^a&=\half\big(\bar\epsilon_+\G^a\Psi_-+\bar\epsilon_-\G^a\Psi_+\big)\,,\nonumber\\
\delta A&=\frac i4\big(\bar\epsilon_+\G_5\Psi_--\bar\epsilon_-\G_5\Psi_+\big)\,,\nonumber\\
\delta\Psi_+&=D\epsilon_+-2\G^aH_{ab}e^b\epsilon_+\,,\nonumber\\
\delta\Psi_-&=D\epsilon_--\frac14e^a\G_a\epsilon_+-iA\,\G_5\epsilon_++2\G^aH_{ab}e^b\epsilon_-\,,\label{susy}
\end{align}
where $H_{ab}={}^*\tilde F_{ab}+i\G_5\tilde F_{ab}$. The terms without $H_{ab}$ are the gauge transformations of the contracted superalgebra, and the terms with $H_{ab}$ are the usual corrections that are proportional to the supercovariant field strength. We have verified the invariance for $\epsilon_+$ and $\epsilon_-$ separately as an exact polynomial identity in the components of the fields, their curvatures and the parameters, with arbitrary values of the curvature, of the Maxwell field strength and of the gravitino curvatures, and without using the field equations \eqref{fieldeqs}. Explicitly, with $\omega^{ab}$ and $\tilde F^{ab}$ held fixed at their values determined by \eqref{torsion} and \eqref{Faux}, the variation of the Lagrangian is $\delta\mathcal{L}=\dd\mathcal{B}$ with
\begin{align}
\mathcal{B}&=\frac i2\big(\bar\epsilon_+\G_a\G_5\Ph_-+\bar\epsilon_-\G_a\G_5\Ph_+\big)e^a+i\big(\bar\Psi_-\G_a\G_5Z_+-\bar\Psi_+\G_a\G_5Z_-\big)e^a\nonumber\\
&\quad+2\hat F\,U+\frac i4\big(U_5\,\bar\Psi_+\Psi_-+\bar\Psi_+\G_5\Psi_-\,U\big)\,,
\end{align}
where $Z_\pm=\G^bH_{bc}e^c\epsilon_\pm$, $U=\bar\epsilon_+\Psi_--\bar\Psi_+\epsilon_-$ and $U_5=\bar\epsilon_+\G_5\Psi_--\bar\Psi_+\G_5\epsilon_-$. All terms of \eqref{Lagrangian} contribute to this identity. In particular, the cubic fermion terms combine by means of the Fierz identity
\begin{equation}
\G_a\Psi_+\,\bar\Psi_+\G^a\Psi_-=-\Psi_+\,\bar\Psi_+\Psi_-+\G_5\Psi_+\,\bar\Psi_+\G_5\Psi_-\,,
\end{equation}
which fixes the coefficient of the quartic term. The Lagrangian is also invariant under local Lorentz transformations and under the local R-symmetry transformations
\begin{equation}
\delta A=\dd\lambda_R\,,\qquad\delta\Psi_-=i\lambda_R\,\G_5\Psi_+\,.\label{Rsym}
\end{equation}

\subsection{Twisted AdS$_4$ and de Sitter Parents}\label{sec:parents}

We now show that \eqref{Lagrangian} is a flat limit of a known theory. The gauging of the superalgebra with $\eps\neq0$ modifies the curvatures \eqref{curvatures} as
\begin{equation}
\hat R^{ab}\to\hat R^{ab}+\frac\eps4e^ae^b-\frac\eps8\bar\Psi_-\G^{ab}\Psi_-\,,\qquad\Ph_+\to\Ph_+-\frac\eps4e^a\G_a\Psi_-+i\eps A\,\G_5\Psi_-\,,\label{epscurv}
\end{equation}
while $\hat R^a$, $\hat F$ and $\Ph_-$ are unchanged. Requiring invariance under the supersymmetry transformations of the deformed superalgebra, within an ansatz of 24 terms that consists of the Lorentz-invariant four-forms allowed by dimensional analysis, namely the seven terms of \eqref{Lagrangian}, the four bilinears $\bar\Psi_\pm\G_{ab}\Psi_\pm e^ae^b$ and $\epsilon_{abcd}\bar\Psi_\pm\G^{ab}\Psi_\pm e^ce^d$, the cosmological term, the term $\hat F\,\bar\Psi_+\G_5\Psi_-$ and eleven further quartic fermion terms, we find that the Lagrangian is unique up to Fierz identities and total derivatives, and is given by
\begin{equation}
\mathcal{L}_\eps=\mathcal{L}\Big|_{\Ph_+\to\Ph_+-\frac\eps4e^a\G_a\Psi_-+i\eps A\G_5\Psi_-}+\frac{\eps}{32}\,\epsilon_{abcd}e^ae^be^ce^d\,.\label{Leps}
\end{equation}
The transformation rules are \eqref{susy} supplemented by
\begin{equation}
\delta\Psi_+\supset-\frac\eps4e^a\G_a\epsilon_-+i\eps A\,\G_5\epsilon_-\,.
\end{equation}
Similarly, the local R-symmetry transformations \eqref{Rsym} are supplemented by $\delta\Psi_+=-i\eps\lambda_R\,\G_5\Psi_-$, in accordance with the last bracket in \eqref{epsbrackets}.
Thus, the Lagrangian depends on $\ell$ only through $\eps$, it is polynomial in $\eps$, and its value at $\eps=0$ is \eqref{Lagrangian}. There is no explicit gravitino mass term in \eqref{Leps}, since the mass terms are contained in $\Ph_\pm$. The last term is the cosmological term, and for $\eps\neq0$ the maximally symmetric vacuum with vanishing graviphoton has the radius $L=2/\sqrt{|\eps|}$.

For $\eps>0$, the Lagrangian \eqref{Leps} is the twisted $\cN=2$ AdS$_4$ supergravity. To see this, we rewrite it in terms of the gravitini $\psi^i$ that are associated with the supercharges $Q^i$,
\begin{equation}
\Psi_+=\frac{1}{\sqrt{2\ell}}\big(\psi^1-i\G_5\psi^2\big)\,,\qquad\Psi_-=\sqrt{\frac\ell2}\,\big(\psi^1+i\G_5\psi^2\big)\,,\qquad A=\ell A_{\rm AdS}\,.\label{gravitinobasis}
\end{equation}
In these variables, the gravitino kinetic term is $\frac i2\eta_{ij}\bar\psi^i\G_a\G_5D\psi^j e^a$, and the continuation $\psi^2\to-i\psi^2$ and $A_{\rm AdS}\to-iA_{\rm AdS}$ maps the Lagrangian and its transformation rules to those of pure $\cN=2$ gauged supergravity \cite{Freedman:1976aw}, in which all kinetic terms have the standard sign. Consequently, in the twisted theory the gravitino $\psi^2$ and the graviphoton have kinetic terms with the wrong sign. The existence of the flat limit can also be understood in these variables. At fixed $\Psi_\pm$, the only terms of the Lagrangian that diverge as $\ell\to\infty$ are the two gravitino kinetic terms, which contribute
\begin{equation}
\pm\frac{i\ell}{4}\,\bar\Psi_+\G_a\G_5D\Psi_+\,e^a\,,
\end{equation}
where the upper sign refers to $\psi^1$ and the lower sign to $\psi^2$. These contributions cancel precisely because of the indefinite internal metric \eqref{eta}. For the standard real form, the same change of variables yields divergent gravitino terms and no finite gravitino kinetic term. Hence, the flat limit that we consider exists only for the twisted theory.

For $\eps<0$, the Lagrangian \eqref{Leps} is real and invariant, and it describes $\cN=2$ de Sitter supergravity. Its gravitini are Majorana spinors in the variables $\Psi_\pm$, while in terms of $\psi^i$ they satisfy a reality condition that relates $\psi^1$ to $\psi^2$. We have compared $\mathcal{L}_\eps$ with the complete action of \cite{Boulanger:2026}, which is written in terms of a Dirac gravitino $\psi$ and is of second order in the graviphoton. With $\lambda=1/(2\ell)$, so that $\eps=-4\lambda^2$, and after a field redefinition of the form
\begin{align}
\psi&=-\sqrt\ell\,e^{-i\pi\G_5/4}\Psi_+-\frac{i}{\sqrt\ell}\,e^{i\pi\G_5/4}\Psi_-\,,\nonumber\\
\bar\psi&=\sqrt\ell\,\bar\Psi_+\,e^{-i\pi\G_5/4}-\frac{i}{\sqrt\ell}\,\bar\Psi_-\,e^{i\pi\G_5/4}\,,
\end{align}
together with the identifications $e^a_{\text{\cite{Boulanger:2026}}}=-e^a$ and $\kappa A_{\text{\cite{Boulanger:2026}}}=-2\sqrt2\,A$ for the vierbein and the graviphoton, we find that the two actions are related by
\begin{equation}
\kappa^2I_{\text{\cite{Boulanger:2026}}}=\int\Big\{\mathcal{L}_\eps-\frac{1}{8\lambda^2}\,\epsilon_{abcd}R^{ab}(\omega)R^{cd}(\omega)+\dd\Big[\frac{1}{4\lambda}\big(\bar\psi\,R(Q)+\bar R(Q)\,\psi\big)\Big]\Big\}\,,\label{BLT}
\end{equation}
where the auxiliary field $\tilde F^{ab}$ is eliminated by \eqref{Faux} and $R(Q)$ is the gravitino curvature of \cite{Boulanger:2026}. The supersymmetry transformation rules of the two formulations map to each other. The formulation in terms of curvatures goes back to \cite{MacDowell:1977jt}, the relation between the cosmological constant and the gravitino mass term in pure supergravity was found in \cite{Townsend:1977qa}, and the geometric formulation of extended supergravity was given in \cite{Townsend:1977fz}. The two terms by which the actions differ in \eqref{BLT} are the Euler density and an exact form, and they do not contribute to the field equations. Note, however, that their coefficients diverge in the limit $\lambda\to0$. Therefore, the flat theory is the limit of $\cN=2$ de Sitter supergravity after the topological term and the total derivative in \eqref{BLT} are discarded.

To summarize, the twisted AdS$_4$ supergravity and the de Sitter supergravity are the members with $\eps>0$ and $\eps<0$ of the single family \eqref{Leps}, and the theory \eqref{Lagrangian} is their common value at $\eps=0$. Both parents have a graviphoton with the wrong sign of the kinetic term and an indefinite gravitino kinetic term, and the flat theory inherits both properties. This is how the absence of a positive-definite inner product, which we have found in Section \ref{sec:algebra} at the level of the algebra, manifests itself in the Lagrangian. In particular, when the gravitini vanish, the field equations reduce to those of Einstein-Maxwell theory with the Lagrangian $\half e\big(R+4F_{\mu\nu}F^{\mu\nu}\big)$, that is, with the opposite relative sign with respect to the standard theory.

\section{Boundary Conditions and Asymptotic Symmetries}\label{sec:asymptotic}

In this section, we study the asymptotic symmetries of the flat theory at null infinity. We first fix the gauge and state the boundary conditions. We then determine the residual symmetries, whose parameters depend on the fields, and we show that their algebra is the magnetic super-BMS$_4$ algebra.

\subsection{Radial Gauge and Boundary Conditions}

We expand the gauge field \eqref{gaugefield} in the null infinity basis of Section \ref{sec:algebra} as
\begin{equation}
\mathcal{A}=\ell^nL_n+\bar\ell^n\bar L_n+m^{r,s}M_{r,s}+a\,R_{0,0}+\psi^rG_r+\bar\psi^s\bar G_s+\nu^sN_{0,s}+\bar\nu^r\bar N_{0,r}\,,\label{Abms}
\end{equation}
where $n=0,\pm1$ and $r,s=\pm\half$. We will write $\pm$ for $\pm1$ on the Lorentz components and for $\pm\half$ on all other components. The components of the vierbein are $m^{\pm\pm}=\half(e^0\pm e^3)$ and $m^{\pm\mp}=\half(e^1\mp ie^2)$, so that the metric is $\dd s^2=-4m^{++}m^{--}+4m^{+-}m^{-+}$, and the dictionary for the remaining fields is given in Appendix \ref{app:conventions}. We use the retarded time $u$, the radial coordinate $r$ and the stereographic coordinates $(z,\bz)$ on the sphere, with $\D=1+z\bz$.

A convenient gauge for the asymptotic analysis fixes all radial components of the gauge field at once,
\begin{equation}
\mathcal{A}_r=M_{\frac12,\frac12}\,.\label{radialgauge}
\end{equation}
This condition uses precisely the available gauge freedom, which consists of four diffeomorphisms, six Lorentz transformations, eight supersymmetries and one R-symmetry transformation, and it is the Newman-Unti gauge \cite{Newman:1962cia} with a parallel-propagated frame, extended to the fermions. With \eqref{radialgauge}, the radial components of the curvature are $\mathcal{F}_{r\mu}=\pa_r\mathcal{A}_\mu+[M_{\frac12,\frac12},\mathcal{A}_\mu]$ for $\mu=u,z,\bz$. They do not vanish in general, for instance for the Schwarzschild solution, but they do for the configurations that we consider in this section, which have vanishing curvature, as we discuss below. In that case, the gauge field takes the form
\begin{equation}
\mathcal{A}=b^{-1}(\dd+\mathfrak{a})\,b\,,\qquad b=e^{rM_{1/2,1/2}}\,,\label{bconj}
\end{equation}
where the boundary connection $\mathfrak{a}$ has no component along $\dd r$ and depends only on $(u,z,\bz)$. The only non-vanishing brackets of $M_{\frac12,\frac12}$ are
\begin{equation}
\begin{aligned}
&[M_{\frac12,\frac12},L_{-1}]=M_{-\frac12,\frac12}\,, &\qquad&[M_{\frac12,\frac12},L_0]=\half M_{\frac12,\frac12}\,, &\qquad&[M_{\frac12,\frac12},G_{-\frac12}]=\half N_{0,\frac12}\,,\\
&[M_{\frac12,\frac12},\bar L_{-1}]=M_{\frac12,-\frac12}\,, &\qquad&[M_{\frac12,\frac12},\bar L_0]=\half M_{\frac12,\frac12}\,, &\qquad&[M_{\frac12,\frac12},\bar G_{-\frac12}]=\half\bar N_{0,\frac12}\,.
\end{aligned}
\label{Mbrackets}
\end{equation}
The generators on the right-hand side of \eqref{Mbrackets} commute with $M_{\frac12,\frac12}$, so that taking the bracket with $M_{\frac12,\frac12}$ twice gives zero, and \eqref{bconj} becomes
\begin{equation}
\mathcal{A}=\mathfrak{a}-r\,[M_{\frac12,\frac12},\mathfrak{a}]+M_{\frac12,\frac12}\,\dd r\,.\label{Alin}
\end{equation}
In particular, the fields are at most linear in $r$. Expanding both sides of \eqref{Alin} in the basis \eqref{Abms} and denoting the components of $\mathfrak{a}$ along $M_{r,s}$, $N_{0,s}$ and $\bar N_{0,r}$ by $a^{rs}$, $a_\nu^s$ and $a_{\bar\nu}^r$, we find
\begin{align}
m^{++}&=\dd r+a^{++}-\frac r2(\ell^0+\bar\ell^0)\,,& m^{+-}&=a^{+-}-r\bar\ell^-\,,& m^{-+}&=a^{-+}-r\ell^-\,,& m^{--}&=a^{--}\,,\nonumber\\
\nu^+&=a^+_\nu-\frac r2\psi^-\,,&\bar\nu^+&=a^+_{\bar\nu}-\frac r2\bar\psi^-\,,&\nu^-&=a^-_\nu\,,&\bar\nu^-&=a^-_{\bar\nu}\,,\label{rdep}
\end{align}
while $\ell^n$, $\bar\ell^n$, $\psi^r$, $\bar\psi^s$ and $a$ are equal to their boundary values, since none of the brackets above produces the generators $L_n$, $\bar L_n$, $G_r$, $\bar G_s$ or $R_{0,0}$.

We denote by $\mathfrak{a}_0$ the boundary connection of Minkowski space, which is the vacuum of our analysis, and we use the subscript $0$ for quantities associated with the vacuum. It is given by
\begin{equation}
\mathfrak{a}_0=\half\dd u\,\big(M_{\frac12,\frac12}+M_{-\frac12,-\frac12}\big)+\frac{\dd z}{\D}\big(-L_1+\bz L_0-\bz\bar L_0-\bar L_{-1}\big)+\frac{\dd\bz}{\D}\big(-L_{-1}-zL_0-\bar L_1+z\bar L_0\big)\,,\label{vacuum}
\end{equation}
and, for $\mathfrak{a}=\mathfrak{a}_0$, \eqref{rdep} gives the line element $\dd s^2=-\dd u^2-2\dd u\,\dd r+4r^2\dd z\,\dd\bz/\D^2$ of Minkowski space in retarded coordinates.

We write $\mathfrak{a}=\mathfrak{a}_0+\alpha$. Since the fields are linear in $r$, the terms in the gauge field that grow with $r$ are the same as in Minkowski space provided the deviation $\alpha$ commutes with $M_{\frac12,\frac12}$. By \eqref{Mbrackets}, this requires that the components of $\alpha$ along $L_{-1}$, $\bar L_{-1}$, $G_{-\frac12}$ and $\bar G_{-\frac12}$ vanish, and that its components along $L_0$ and $\bar L_0$ add up to zero. Among the deviations that commute with $M_{\frac12,\frac12}$, we choose the boundary conditions
\begin{align}
\alpha&=\dd z\,\big(\bar T\bar L_1+P_zM_{\frac12,\frac12}+\bar C M_{-\frac12,\frac12}+a_zR_{0,0}+\bar X\bar G_{\frac12}+y\,N_{0,\frac12}+\bar w\bar N_{0,\frac12}+\bar v\bar N_{0,-\frac12}\big)\nonumber\\
&\quad+\dd\bz\,\big(TL_1+P_{\bz}M_{\frac12,\frac12}+C M_{\frac12,-\frac12}+a_{\bz}R_{0,0}+XG_{\frac12}+w\,N_{0,\frac12}+v\,N_{0,-\frac12}+\bar y\bar N_{0,\frac12}\big)\,.\label{bc}
\end{align}
In particular, $\alpha$ has no component along $\dd u$, so that all components of $\mathfrak{a}$ along $\dd u$ are fixed to their vacuum values. Although $L_0-\bar L_0$ also commutes with $M_{\frac12,\frac12}$, we do not include a component along it, since the vanishing of the curvature along $L_{-1}$ and $\bar L_{-1}$ sets it to zero on the flat sector that we consider below. Here, $C$ is the shear, since by \eqref{rdep} the metric contains the term $4rC\,\dd\bz^2/\D$, so that $C_{\bz\bz}=4C/\D$. The functions $T$ and $X$ are needed for the boundary conditions to be preserved by the superrotations and by the supersymmetries with parameter $k$, as we will see below.

In this section, we restrict our attention to the boundary connections of the form \eqref{bc} with vanishing curvature, which we will refer to as the flat sector. It contains the vacuum together with all the configurations that are obtained from it by the residual symmetries that we discuss below. Every such connection is an exact solution of the field equations of Section \ref{sec:sugra} for all values of $r$ for which the vierbein is invertible, which is the case for sufficiently large $r$, since the field equations are homogeneous in the curvatures of the contracted superalgebra. In three dimensions, the vanishing of the curvature is the field equation itself. In four dimensions, it is a restriction, which we make because, on such configurations, the diffeomorphisms and the local supersymmetries \eqref{susy} reduce to gauge transformations of the contracted superalgebra, so that the residual symmetries can be found from the boundary connection alone, as in three dimensions. As in the derivation of the BMS algebra in general relativity, the residual symmetries are then fixed by the gauge and the boundary conditions, while the Lagrangian enters through the surface charges of Section \ref{sec:charges}. The vanishing of the curvature imposes
\begin{align}
\pa_uT&=0\,,&(\D\pa_z-\bz)T&=0\,,&\pa_uC&=\half T\,,\nonumber\\
\pa_uX&=0\,,&\big(\D\pa_z-\tfrac{\bz}{2}\big)X&=0\,,&\pa_uv&=\frac14X\,,\nonumber\\
P_{\bz}&=-(\D\pa_z-\bz)C\,,& w&=-\big(\D\pa_z-\tfrac{\bz}{2}\big)v\,,\label{orbit}
\end{align}
together with $\pa_uy=\pa_uw=\pa_ua_z=\pa_ua_{\bz}=0$ and the corresponding equations for the barred fields. In particular, $T=\D\,h(\bz)$ and $X=\sqrt\D\,x(\bz)$ for arbitrary functions $h$ and $x$. Note that the field $v$ of the second gravitino grows linearly in $u$ when $X$ does not vanish, which reflects the fact that $\Psi_+$ acts as a source for $\Psi_-$.

The remaining components of the curvature, which are those along $\dd z\,\dd\bz$, give
\begin{align}
0&=\D\,\mathcal{B}-C\bar T+\bar CT-Xy+\bar X\bar y\,,\qquad\mathcal{B}=\pa_z^2C-\pa_{\bz}^2\bar C\,,\nonumber\\
0&=\pa_za_{\bz}-\pa_{\bz}a_z+\half\big(X\bar v+\bar Xv\big)\,,\nonumber\\
0&=\pa_{\bz}y-\frac{z}{2\D}\,y+\D\pa_z^2v+\bz\,\pa_zv-\frac{\bz^2}{4\D}\,v-\bar Tv+\half\bar CX+a_{\bz}\bar X\,,\label{flatzz}
\end{align}
together with
\begin{equation}
0=\pa_z\bar y-\frac{\bz}{2\D}\,\bar y+\D\pa_{\bz}^2\bar v+z\,\pa_{\bz}\bar v-\frac{z^2}{4\D}\,\bar v-T\bar v+\half C\bar X-a_zX\,,\label{flatzzbar}
\end{equation}
where the sign of the last term follows from $a^*=-a$. Note that these equations are non-trivial even in the absence of fermions. In that case and for $T=0$, the first one states that the magnetic part $\mathcal{B}$ of the shear vanishes, as is the case for a shear that is generated by a supertranslation, and the second one states that the graviphoton is locally pure gauge. In the presence of fermions, the third one determines $y$ in terms of $v$ up to a term of the form $\sqrt\D\,g(z)$.

By \eqref{rdep}, the line element of the flat sector is
\begin{equation}
\dd s^2=-\dd u^2-2\dd u\,\dd r-2\dd u\,\big(P_z\,\dd z+P_{\bz}\,\dd\bz\big)+\frac{4r^2}{\D^2}\,\dd z\,\dd\bz+\frac{4r}{\D}\big(C\,\dd\bz^2+\bar C\,\dd z^2\big)+4C\bar C\,\dd z\,\dd\bz\,,\label{flatmetric}
\end{equation}
which is exact in $r$. It has the standard form at null infinity, with $g_{AB}=r^2\gamma_{AB}+rC_{AB}+\mathcal{O}(1)$, where $\gamma_{AB}$ is the metric of the unit sphere, and with $g_{uA}=\half D^BC_{AB}$ by \eqref{orbit}. Configurations with mass, such as the Schwarzschild solution, are not flat, and we turn to them in Section \ref{sec:charges}.

\subsection{Residual Symmetries}

The gauge transformations of the boundary connection are $\delta\mathfrak{a}=\dd q+[\mathfrak{a},q]$, where the parameter $q$ takes values in the contracted superalgebra. We denote its components along $L_n$, $M_{r,s}$, $G_r$, $N_{0,s}$ and $R_{0,0}$ by $\Lambda^n$, $\tau^{rs}$, $\eta^r$, $\zeta^s$ and $\lambda$, respectively, and similarly for the barred generators. At the vacuum \eqref{vacuum}, the transformations that preserve the boundary conditions \eqref{bc} are parametrized by eight arbitrary functions
\begin{equation}
Y(\bz)\,,\quad\bar Y(z)\,,\quad t(z,\bz)\,,\quad k(\bz)\,,\quad\bar k(z)\,,\quad n(z,\bz)\,,\quad\bar n(z,\bz)\,,\quad\lambda(z,\bz)\,,
\end{equation}
of which $k$, $\bar k$, $n$ and $\bar n$ are Grassmann-odd. The corresponding parameter, which we denote by $q_0$, is given by
\begin{align}
\Lambda^-&=-\frac{Y}{\D}\,,&\Lambda^0&=Y'-\frac{2zY}{\D}\,,&\Lambda^+&=-\frac\D2\pa_{\bz}\Lambda^0\,,\nonumber\\
\eta^-&=\frac{k}{\sqrt\D}\,,&\eta^+&=-\sqrt\D\,k'+\frac{zk}{\sqrt\D}\,,\nonumber\\
\tau^{--}&=\mathcal{Q}\,,&\tau^{+-}&=-\D\pa_{\bz}\mathcal{Q}\,,&\tau^{-+}&=-\D\pa_z\mathcal{Q}\,,\nonumber\\
\tau^{++}&=\mathcal{Q}-\D\pa_z\tau^{+-}+\bz\,\tau^{+-}\,,&\mathcal{Q}&=\frac{t}{2\D}+\frac u4\big(\Lambda^0+\bar\Lambda^0\big)\,,\nonumber\\
\zeta^-&=\frac{n}{\sqrt\D}+\frac u4\eta^+\,,&\zeta^+&=-\sqrt\D\,\pa_zn+\frac{\bz\,n}{\sqrt\D}-\frac u4\eta^-\,,\label{vacparam}
\end{align}
together with the barred components, which are obtained by exchanging $z$ with $\bz$ and the barred with the unbarred functions. Here, a prime denotes the derivative of a function of a single variable. The dependence on $u$ is forced by the boundary conditions. The functions $Y$ and $\bar Y$ generate superrotations, $t$ generates supertranslations, and $\lambda$ generates the large R-symmetry transformations. The odd functions $k$ and $\bar k$ parametrize the supersymmetries that descend from $Q_+$, and $n$ and $\bar n$ those that descend from $Q_-$. Note that $k$ depends on a single variable, like $Y$, whereas $n$ is an arbitrary function on the sphere, like $t$.

The variations of the boundary fields at the vacuum are
\begin{align}
\delta T&=-\frac\D2Y'''\,,&\delta C&=-\half\pa_{\bz}^2t-\frac{u\D}{4}Y'''\,,&\delta X&=-\sqrt\D\,k''\,,\nonumber\\
\delta v&=\frac{\pa_{\bz}n}{\sqrt\D}-\frac u4\sqrt\D\,k''\,,&\delta y&=-\sqrt\D\,\pa_z^2n\,,&\delta w&=-\frac{\D\pa_z\pa_{\bz}n-\bz\,\pa_{\bz}n}{\sqrt\D}\,,\label{vacvar}
\end{align}
together with $\delta P_{\bz}=\half(\D\pa_z-\bz)\pa_{\bz}^2t$ and $\delta P_z=\half(\D\pa_{\bz}-z)\pa_z^2t$, which follow from \eqref{orbit}, and $\delta a_A=\pa_A\lambda$, where $A=z,\bz$. Thus, $T$ and $X$ transform inhomogeneously with the third derivative of $Y$ and the second derivative of $k$, respectively, as the components of a superconformal stress tensor multiplet do. The transformations that leave the vacuum invariant are those with $Y'''=0$, $k''=0$, $\pa_z^2t=\pa_{\bz}^2t=0$, $\pa_{\bz}n=\pa_z^2n=0$ and constant $\lambda$, together with their barred counterparts. These are precisely the generators of the contracted superalgebra \eqref{wedge}.

Away from the vacuum, the parameters \eqref{vacparam} no longer preserve the boundary conditions, and they have to be supplemented by terms that depend on the fields. The residual parameter is $q=q_0+\mathcal{C}$, where $\mathcal{C}$ is linear in the fields and its non-vanishing components are
\begin{align}
\mathcal{C}^{L_1}&=YT-\frac{\sqrt\D}{2}kX\,,&\mathcal{C}^{G_{1/2}}&=YX\,,\nonumber\\
\mathcal{C}^{M_{1/2,-1/2}}&=YC-\sqrt\D\,kv\,,&\mathcal{C}^{N_{0,-1/2}}&=Yv\,,\nonumber\\
\mathcal{C}^{M_{1/2,1/2}}&=YP_{\bz}+\bar YP_z-\sqrt\D\,kw-\sqrt\D\,\bar k\bar w\,,&\mathcal{C}^{N_{0,1/2}}&=Yw+\bar Yy-\sqrt\D\,\bar ka_z\,,\nonumber\\
\mathcal{C}^{R_{0,0}}&=Ya_{\bz}+\bar Ya_z\,,\label{completion}
\end{align}
together with the barred components $\mathcal{C}^{\bar L_1}=\bar Y\bar T-\frac{\sqrt\D}{2}\bar k\bar X$, $\mathcal{C}^{\bar G_{1/2}}=\bar Y\bar X$, $\mathcal{C}^{M_{-1/2,1/2}}=\bar Y\bar C-\sqrt\D\,\bar k\bar v$, $\mathcal{C}^{\bar N_{0,-1/2}}=\bar Y\bar v$ and $\mathcal{C}^{\bar N_{0,1/2}}=Y\bar y+\bar Y\bar w+\sqrt\D\,ka_{\bz}$. Here, the order of the odd factors is as written. The terms that are proportional to $Y$ and $\bar Y$ are of the form $\iota_\xi\alpha$ with
\begin{equation}
\xi=Y\pa_{\bz}+\bar Y\pa_z+\frac u2\big(\Lambda^0+\bar\Lambda^0\big)\pa_u\,,
\end{equation}
which shows that the superrotations act on the boundary fields as diffeomorphisms of the boundary. The supertranslations, the supersymmetries with parameters $n$ and $\bar n$ and the R-symmetry transformations do not need any correction. The supersymmetries with parameters $k$ and $\bar k$, on the other hand, require a field-dependent Lorentz transformation that is proportional to $kX$ and field-dependent translations that are proportional to $kv$ and $kw$, as well as a field-dependent transformation along $\bar N_{0,1/2}$ in the presence of the graviphoton. With these terms, the boundary conditions \eqref{bc} are preserved on the flat sector \eqref{orbit}. Since $\mathcal{C}$ is linear in the fields, the variation of $\alpha$ is at most quadratic in the fields, and therefore this statement is exact.

\subsection{The Algebra}

Since the parameters depend on the fields, the algebra of the residual symmetries is not given by the commutator of the parameters alone, and one needs to take into account their variation. The adjusted bracket is defined as
\begin{equation}
q_{12}=-[q_1,q_2]-\delta_1q_2+\delta_2q_1\,,\label{adjusted}
\end{equation}
where $\delta_1q_2$ denotes the variation of the field-dependent part of $q_2$ under the transformation with parameter $q_1$, and the fermionic parameters include their odd constants. The necessity of the last two terms can be seen already at the vacuum and at $u=0$. In the following statements, as in \eqref{functionalgebra} below, the functions are commuting profiles. For two odd profiles, the bracket in the first term of \eqref{adjusted} is the anticommutator, and the sign of the last term is reversed, so that both correction terms enter with a minus sign. The first term of \eqref{adjusted} for two parameters of the form \eqref{vacparam} with the odd functions $k_1$ and $k_2$ has the Lorentz components of a superrotation with $Y=k_1k_2$, except for its component along $L_1$, which differs by $\frac\D2(k_1''k_2+k_1k_2'')$. Similarly, the first term for the parameters with the functions $k$ and $n$ has the form of a supertranslation with $t=-2kn$, except for its components $\tau^{+-}$ and $\tau^{++}$, which differ by $-k\,\pa_{\bz}n$ and $k(\D\pa_z-\bz)\pa_{\bz}n$, respectively. By \eqref{vacvar} and \eqref{completion}, these are precisely the variations of the field-dependent terms $-\frac{\sqrt\D}{2}kX$, $-\sqrt\D\,kv$ and $-\sqrt\D\,kw$, and they are cancelled by the last two terms of \eqref{adjusted}. For $u\neq0$, the first term contains further terms that are proportional to $u$, which are cancelled in the same way by the $u$-dependent parts of \eqref{vacvar}.

We have computed the adjusted bracket for all pairs of the eight types of residual symmetries on the flat sector, keeping all components of the parameters and their full dependence on $u$. Since $\mathcal{C}$ is linear in the fields, the adjusted bracket is at most quadratic in the fields, so that this computation is exact. For the pairs of parameters with the functions $(Y,\bar Y)$, $(Y,\bar k)$, $(\bar Y,k)$ and $(k,\bar k)$, the bracket closes up to terms that are proportional to the components of the curvature along $\dd z\,\dd\bz$, which vanish by \eqref{flatzz} and \eqref{flatzzbar}. For all other pairs, the equations \eqref{orbit} are sufficient. The result is again a residual parameter, with functions $(Y_{12},\bar Y_{12},t_{12},k_{12},\bar k_{12},n_{12},\bar n_{12},\lambda_{12})$ that do not depend on the fields. In terms of commuting profiles, they are given by
\begin{align}
Y_{12}&=Y_1Y_2'-Y_2Y_1'+k_1k_2\,,\nonumber\\
k_{12}&=\Big[Y_1k_2'-\half Y_1'k_2\Big]-(1\leftrightarrow2)\,,\nonumber\\
t_{12}&=\Big[Y_1\pa_{\bz}t_2-\half Y_1't_2+\bar Y_1\pa_zt_2-\half\bar Y_1't_2-(1\leftrightarrow2)\Big]-2(k_1n_2+k_2n_1)-2(\bar k_1\bar n_2+\bar k_2\bar n_1)\,,\nonumber\\
n_{12}&=\Big[Y_1\pa_{\bz}n_2+\bar Y_1\pa_zn_2-\half\bar Y_1'n_2+\frac14\big(k_2\pa_{\bz}t_1-t_1k_2'\big)+\bar k_1\lambda_2\Big]-(1\leftrightarrow2)\,,\nonumber\\
\lambda_{12}&=\Big[Y_1\pa_{\bz}\lambda_2+\bar Y_1\pa_z\lambda_2-(1\leftrightarrow2)\Big]-\half\Big[k_1\pa_{\bz}\bar n_2-\bar n_2k_1'+(1\leftrightarrow2)\Big]\nonumber\\
&\quad+\half\Big[\bar k_1\pa_zn_2-n_2\bar k_1'+(1\leftrightarrow2)\Big]\,,\label{functionalgebra}
\end{align}
together with
\begin{equation}
\bar n_{12}=\Big[Y_1\pa_{\bz}\bar n_2-\half Y_1'\bar n_2+\bar Y_1\pa_z\bar n_2+\frac14\big(\bar k_2\pa_zt_1-t_1\bar k_2'\big)-k_1\lambda_2\Big]-(1\leftrightarrow2)\,,
\end{equation}
and the expressions for $\bar Y_{12}$ and $\bar k_{12}$ that follow from those for $Y_{12}$ and $k_{12}$ by barring all functions. The bracket is antisymmetric except between two odd elements, where it is symmetric, and it satisfies the graded Jacobi identity. Thus, the structure functions are field-independent, and the residual symmetries form a Lie superalgebra.

In order to exhibit this superalgebra, we introduce the modes
\begin{align}
L_n&\ \leftrightarrow\ Y=-\bz^{\,n+1}\,,&\bar L_n&\ \leftrightarrow\ \bar Y=-z^{n+1}\,,&M_{r,s}&\ \leftrightarrow\ t=\bz^{\,r+\frac12}z^{s+\frac12}\,,\nonumber\\
G_r&\ \leftrightarrow\ k=i\,\bz^{\,r+\frac12}\,,&\bar G_s&\ \leftrightarrow\ \bar k=i\,z^{s+\frac12}\,,&R_{k,n}&\ \leftrightarrow\ \lambda=-\half z^k\bz^{\,n}\,,\nonumber\\
N_{k,s}&\ \leftrightarrow\ n=\frac i2\,\bz^{\,k}z^{s+\frac12}\,,&\bar N_{k,s}&\ \leftrightarrow\ \bar n=\frac i2\,z^k\bz^{\,s+\frac12}\,,\label{modes}
\end{align}
with $n,k\in\mathbb{Z}$ and $r,s\in\mathbb{Z}+\half$. The first index of $M_{r,s}$ and $N_{k,s}$ refers to the power of $\bz$, and that of $R_{k,n}$ and $\bar N_{k,s}$ to the power of $z$. From \eqref{functionalgebra}, we obtain
\begin{align}
[L_n,L_m]&=(n-m)L_{n+m}\,,&[L_m,M_{r,s}]&=\big(\tfrac m2-r\big)M_{m+r,s}\,,\nonumber\\
\{G_r,G_s\}&=L_{r+s}\,,&\{G_r,N_{m,s}\}&=M_{r+m,s}\,,\nonumber\\
[L_n,G_r]&=\big(\tfrac n2-r\big)G_{n+r}\,,&[M_{r,s},G_p]&=\half(r-p)N_{r+p,s}\,,\nonumber\\
[L_n,N_{k,s}]&=-k\,N_{n+k,s}\,,&[\bar L_n,N_{k,r}]&=\big(\tfrac n2-r\big)N_{k,n+r}\,,\nonumber\\
\{G_r,\bar N_{k,s}\}&=\half(r-s)R_{k,r+s}\,,&[R_{k,n},G_r]&=-\bar N_{k,r+n}\,,\nonumber\\
[L_k,R_{m,n}]&=-n\,R_{m,k+n}\,,\label{superBMS}
\end{align}
and the brackets that involve the barred generators,
\begin{align}
[\bar L_n,\bar L_m]&=(n-m)\bar L_{n+m}\,,&[\bar L_n,M_{r,s}]&=\big(\tfrac n2-s\big)M_{r,n+s}\,,\nonumber\\
\{\bar G_r,\bar G_s\}&=\bar L_{r+s}\,,&\{\bar G_p,\bar N_{k,s}\}&=M_{s,p+k}\,,\nonumber\\
[\bar L_n,\bar G_r]&=\big(\tfrac n2-r\big)\bar G_{n+r}\,,&[M_{r,s},\bar G_p]&=\half(s-p)\bar N_{s+p,r}\,,\nonumber\\
[\bar L_n,\bar N_{k,s}]&=-k\,\bar N_{n+k,s}\,,&[L_n,\bar N_{k,s}]&=\big(\tfrac n2-s\big)\bar N_{k,n+s}\,,\nonumber\\
\{\bar G_p,N_{k,s}\}&=-\half(p-s)R_{p+s,k}\,,&[R_{k,n},\bar G_p]&=N_{n,k+p}\,,\nonumber\\
[\bar L_k,R_{m,n}]&=-m\,R_{m+k,n}\,,\label{superBMSbar}
\end{align}
with all other brackets vanishing. This is the magnetic super-BMS$_4$ algebra of \cite{Ozkan:2026twisted,Zheng:2025}. Its global part, which is obtained by restricting to $n=0,\pm1$, $r,s=\pm\half$ and to the generators $N_{0,s}$, $\bar N_{0,r}$ and $R_{0,0}$, is the contracted superalgebra \eqref{wedge}. The supercharges $G_r$ and $\bar G_r$ extend the two Virasoro algebras of superrotations to two copies of the $\cN=1$ super-Virasoro algebra without central charge, and they act on the supertranslations $M_{r,s}$ and on the nilpotent supercharges $N_{k,s}$ and $\bar N_{k,s}$, which form an abelian ideal together with $R_{k,n}$.

The reality conditions on the parameters follow from the Majorana conditions on $\epsilon_\pm$. With a conjugation that reverses the order of Grassmann-odd factors, they read
\begin{equation}
\bar Y=Y^*\,,\qquad t^*=t\,,\qquad\lambda^*=-\lambda\,,\qquad\bar k=ik^*\,,\qquad\bar n=in^*\,,\label{reality}
\end{equation}
where $k$, $\bar k$, $n$ and $\bar n$ are the anticommuting parameters. Note that \eqref{functionalgebra} is written for commuting profiles, which are obtained by stripping off the odd constants of the parameters. Since an odd parameter multiplies an odd generator, the commutator of two transformations with odd constants $\theta_1$ and $\theta_2$ is related to the anticommutator of the generators by
\begin{equation}
[\theta_1G,\theta_2G]=-\theta_1\theta_2\{G,G\}\,,
\end{equation}
and it is the bracket of the anticommuting parameters, with this sign taken into account, that is compatible with \eqref{reality}. For the commuting profiles themselves, the corresponding conditions are $\bar k=\pm k^*$ and $\bar n=\pm n^*$ with a common sign. The factors of $i$ in the modes \eqref{modes} select a complex basis of the algebra and do not correspond to a rescaling of the odd parameters, which would be in conflict with \eqref{reality}.

Two remarks are in order. First, the modes of the superrotations and of the supersymmetries $G_r$ beyond the global part have poles on the sphere, as in the purely bosonic case \cite{Barnich:2009se,Barnich:2010eb}. The algebra \eqref{superBMS} is the algebra of the local residual symmetries, and its realization in terms of charges for the singular modes requires a prescription, to which we come back in Section \ref{sec:charges}. Second, our analysis is restricted to the flat sector. For generic data of the form \eqref{bc} with non-vanishing curvature, the gauge transformations of the boundary connection no longer coincide with the supersymmetry transformations \eqref{susy}, and the fields acquire an expansion in inverse powers of $r$. We have checked on a family of exact radiative solutions of the gravitino equations, with $X$ and $v$ depending on an arbitrary function of $u$ and $\bz$, that the supersymmetries with parameters $k$ and $\bar k$ preserve the leading boundary conditions once a tail of order $1/r$ in the Lorentz connection is allowed. This family is presented in Appendix \ref{app:radiative}. The algebra of the residual symmetries on generic radiative data is left for future work.

\section{Surface Charges}\label{sec:charges}

On the smooth configurations of the flat sector of Section \ref{sec:asymptotic}, all surface charges vanish for smooth parameters. In order to test the brackets of the charges, we therefore go beyond the flat sector, and we consider non-radiative backgrounds with mass and angular momentum aspects and with vanishing graviphoton, whose curvature does not vanish. In this section, we compute the surface charges of the residual symmetries on these backgrounds by means of the covariant phase space method \cite{Iyer:1994ys}, starting from the first-order Lagrangian \eqref{Lagrangian}. For the related cohomological construction of the surface charges, see \cite{Barnich:2001jy}. We work in the Bondi gauge and to first order in the fermions, and the parameters of the residual symmetries have the same leading terms as in Section \ref{sec:asymptotic}. The charges are computed directly in the flat theory, and we do not attempt to obtain them as limits of the charges of the parent theories.

\subsection{Presymplectic Potential and Charge Forms}

On the shell of the auxiliary field $\tilde F^{ab}$, the presymplectic potential of \eqref{Lagrangian} is given by
\begin{equation}
\Theta(\delta)=\frac14\epsilon_{abcd}\,\delta\omega^{ab}e^ce^d-\frac i2\big(\bar\Psi_+\G_a\G_5\delta\Psi_-+\bar\Psi_-\G_a\G_5\delta\Psi_+\big)e^a+\delta A\,\big(8\star\hat F+2\bar\Psi_+\Psi_-\big)\,.\label{Theta}
\end{equation}
For each symmetry, the presymplectic current $\omega(\delta_1,\delta_2)=\delta_1\Theta(\delta_2)-\delta_2\Theta(\delta_1)$ evaluated on a symmetry variation is the exterior derivative of a two-form $k$ up to terms that vanish on-shell. For Lorentz transformations with parameter $\lambda^{ab}$, which act on the vierbein as $\delta e^a=\lambda^a{}_be^b$, for R-symmetry transformations and for the two supersymmetries, we obtain
\begin{align}
k_\lambda&=-\half\epsilon_{abcd}\lambda^{ab}\delta e^c\,e^d\,,& k_{\epsilon_+}&=\bar\epsilon_+\Big[\frac i2\G_a\G_5\big(2\delta\Psi_-\,e^a+\Psi_-\,\delta e^a\big)+2\delta A\,\Psi_-\Big]\,,\nonumber\\
k_R&=\lambda_R\,\delta\big(8\star\hat F+2\bar\Psi_+\Psi_-\big)\,,& k_{\epsilon_-}&=\bar\epsilon_-\Big[\frac i2\G_a\G_5\big(2\delta\Psi_+\,e^a+\Psi_+\,\delta e^a\big)-2\delta A\,\Psi_+\Big]\,,\label{chargeforms}
\end{align}
and for diffeomorphisms $k_\xi=\delta Q_\xi-\iota_\xi\Theta$, where $\xi$ is held fixed in the variation, with
\begin{equation}
Q_\xi=\frac14\epsilon_{abcd}\big(\iota_\xi\omega^{ab}\big)e^ce^d+\frac i2\big(\bar\Psi_+\G_a\G_5\,\iota_\xi\Psi_-+\bar\Psi_-\G_a\G_5\,\iota_\xi\Psi_+\big)e^a+\big(\iota_\xi A\big)\big(8\star\hat F+2\bar\Psi_+\Psi_-\big)\,.
\end{equation}
Note that $\epsilon_+$ is paired with the variation of $\Psi_-$ and $\epsilon_-$ with that of $\Psi_+$, as a consequence of the off-diagonal kinetic term. Hence, the charges of the supersymmetries $G_r$ are built from the gravitino that gauges $N_{k,s}$, and vice versa. Translations are not gauge symmetries of the four-dimensional Lagrangian off-shell, and we treat a translation parameter as a diffeomorphism together with compensating Lorentz, supersymmetry and R-symmetry transformations. We normalize the charges as $\delta Q=2i\int\dd^2z\,k_{z\bz}$ with $\dd^2z=\dd x\,\dd y$ and $z=x+iy$, which gives $\delta Q_{\pa_u}=8\pi\,\delta m$ for the Schwarzschild solution in the units $8\pi G=1$ of \eqref{Lagrangian}.

\subsection{Bosonic Charges}

In the Bondi gauge, the non-radiative bosonic backgrounds are characterized by the shear $C_{AB}$, the mass aspect $M$ and the angular momentum aspect $N_A$, with vanishing news. The metric satisfies
\begin{align}
g_{uu}&=-1+\frac{2M}{r}+\mathcal{O}(r^{-2})\,,& g_{ur}&=-1+\mathcal{O}(r^{-2})\,,\nonumber\\
g_{uA}&=\half D^BC_{AB}+\mathcal{O}(r^{-1})\,,& g_{AB}&=r^2\gamma_{AB}+rC_{AB}+\mathcal{O}(1)\,,\label{bondifalloff}
\end{align}
where $N_A$ appears in the term of order $1/r$ in $g_{uA}$ \cite{Barnich:2011mi}, and the corresponding frame is given in Appendix \ref{app:bondi}. In our variables, the shear is $C_{\bz\bz}=4C/\D$ and $C_{zz}=4\bar C/\D$. The residual diffeomorphisms are parametrized by $f=t/\D+\frac u2D_AY^A$ and by the conformal Killing vectors $Y^A$ of the sphere, and each of them is accompanied by a compensating Lorentz transformation that preserves the choice of frame. We find that the charges are finite and integrable, and that they are given by
\begin{equation}
Q_{f,Y}=\frac{1}{16\pi G}\oint\dd^2\Omega\,\Big[4fM+Y^A\Big(2N_A+\frac{1}{16}\pa_A\big(C_{BC}C^{BC}\big)\Big)\Big]\,,\label{BTcharges}
\end{equation}
which are precisely the BMS charges of \cite{Barnich:2011mi} in the absence of news. There are no terms of order $r^2$, and the only terms of order $r$ are total derivatives on the sphere. By \eqref{chargeforms}, the charge of the R-symmetry transformations is $8\oint\lambda_R\star\hat F$ to this order, which vanishes on neutral backgrounds.

\subsection{Fermionic Charges and their Brackets}

We now turn to the supersymmetries. In the Bondi gauge, we impose that the radial components of the gravitini and of the graviphoton vanish, together with the fall-offs
\begin{equation}
\psi^+=X\,\dd\bz+\mathcal{O}(r^{-1})\,,\qquad\psi^-=\mathcal{O}(r^{-2})\,,\qquad\nu^\pm=\nu^\pm_A\,\dd x^A+\mathcal{O}(r^{-1})\,,\label{falloff}
\end{equation}
with $\nu^-_z=\mathcal{O}(r^{-1})$, and similarly for the barred fields. The leading coefficients are the boundary fields of Section \ref{sec:asymptotic}. These fall-offs follow from the radial components of the field equations, once we require that the fields have finite limits at large $r$ with an expansion in inverse powers of $r$ and without logarithms, and that their leading terms are those of Section \ref{sec:asymptotic}. For instance, a term of order $1/r$ in $\psi^-$ would lead to a logarithm in $\nu^+$, so that $\psi^-$ has to be of order $r^{-2}$. The residual supersymmetries are obtained by solving the radial equations $\delta\psi_r=\delta\nu_r=0$ on the background. Their leading coefficients are those of \eqref{vacparam}, and we find that they preserve the fall-offs \eqref{falloff} on a general non-radiative background. The Bondi frame and the first subleading terms of the parameters are given in Appendix \ref{app:bondi}. In particular,
\begin{equation}
\zeta^+=-\frac r2\,\eta^-+\mathcal{O}(1)\,,
\end{equation}
so that the parameter $\epsilon_-$ of a supersymmetry $G_r$ grows linearly with $r$. Nevertheless, the charges are finite. In all brackets, the terms of order $r^2$ cancel identically before integration, and the terms of order $r$, which carry the growth of $\epsilon_-$, are total derivatives on the sphere. For the smooth parameters, they integrate to zero.

To first order in the fermions and at fixed bosonic background, the charges of the supersymmetries are linear in the gravitini and are therefore integrable in the fermionic directions. Around Minkowski space, they are given by
\begin{equation}
Q_n=-8\int\dd^2z\,\frac{\Xi\,n}{\D^{3/2}}\,,\qquad Q_k=2\int\dd^2z\,\frac{u\,\Xi\,(\D k'-zk)-4\,\Sigma\,k}{\D^{3/2}}\,,\label{fermioniccharges}
\end{equation}
where $\Xi$ is the coefficient of $\dd z/r$ in $\psi^+$ and $\Sigma$ is the coefficient of $\dd\bz/r$ in $\nu^+$. Thus, the charges are determined by subleading data of the gravitini, and both towers of supersymmetries have non-vanishing charges. In the presence of shear, \eqref{fermioniccharges} receives corrections that are bilinear in the shear and in the leading gravitino data. On the flat sector, both $\Xi$ and $\Sigma$ vanish, since the fields \eqref{rdep} have no terms of order $1/r$.

The bracket of two charges is obtained from the variation of one charge under the transformation generated by the other. With our conventions, a representation of the algebra corresponds to $\delta_2Q_1=-Q_{12}$, where the functions with the label $12$ are those of \eqref{functionalgebra}. On the Schwarzschild background with mass $m$, we find
\begin{equation}
\delta_nQ_k=16\,m\int\dd^2z\,\frac{kn}{\D^3}=-Q_{f=-2kn/\D}\,,\qquad\delta_{k_2}Q_{k_1}=-Q_{Y=k_1k_2}\,,\label{Schw}
\end{equation}
where the charges on the right-hand side are the supertranslation and the superrotation charges \eqref{BTcharges}. The first equation realizes the bracket $\{G_r,N_{k,s}\}=M_{r+k,s}$ and has a simple origin. To this order, the bracket is the integral of $\bar\epsilon_+\G_a\G_5D\epsilon_-\,e^a$, which is a two-form of the Witten-Nester type \cite{Witten:1981mf,Nester:1981bjx}, and it gives the mass. The second equation is consistent with $\{G_r,G_s\}=L_{r+s}$, but for the global supersymmetries it is satisfied trivially, since the superrotation charge on the right-hand side is proportional to the integral of $D_AY^A$ over the sphere and vanishes on this background. The barred supersymmetries satisfy the same relations with $k$ and $n$ replaced by $\bar k$ and $\bar n$, all other brackets of two supersymmetries vanish, and there is no central extension. A non-trivial test of the second equation is provided by the backgrounds with an angular momentum aspect that we consider in Section \ref{sec:dual}. The bracket of $G_r$ with $\bar N_{k,s}$ can be tested on a charged background. On the Reissner-Nordstr\"om solution with electric charge $q_e$, which has $A=q_e\,\dd u/r$ and $F=1-2m/r-4q_e^2/r^2$ in the frame of Appendix \ref{app:bondi}, we find $\delta_{\bar n}Q_k=-Q_R$, where $Q_R=8\oint\lambda_R\star\hat F$ is the charge of the R-symmetry transformation with $\lambda_R=-i\lambda_{12}$ and $\lambda_{12}=-\half(k\,\pa_{\bz}\bar n-\bar n\,k')$, as in \eqref{functionalgebra}. This is the bracket $\{G_r,\bar N_{k,s}\}=\half(r-s)R_{k,r+s}$ of \eqref{superBMS}, and the first equation of \eqref{Schw} is not modified by the charge.

\subsection{Dual Charges}\label{sec:dual}

On a general non-radiative background, the brackets of the supersymmetries reproduce the mass aspect and the angular momentum aspect of \eqref{BTcharges} exactly, but they contain additional terms that depend on the shear. In terms of the magnetic part $\mathcal{B}$ of the shear defined in \eqref{flatzz}, we find
\begin{align}
\delta_nQ_k+Q_{f=-2kn/\D}&=4\int\dd^2z\,\big(k\,\mathcal{B}+2\bar C\,k''\big)n\,,\label{GNrem}\\
\delta_{k_2}Q_{k_1}+Q_{Y=k_1k_2}&=\int\dd^2z\,\Big[2Y\big(C\pa_{\bz}\bar C-\bar C\pa_{\bz}C\big)-4Y'C\bar C\Big]_{Y=k_1k_2}\,,\label{GGrem}
\end{align}
where the second equation holds for $k_1''=k_2''=0$ and the order of the odd factors is that of the left-hand side. The brackets of the barred supersymmetries give the complex conjugate expressions. For a shear that is generated by a supertranslation, $C=-\half\pa_{\bz}^2s$ and $\bar C=-\half\pa_z^2s$ with real $s$, the magnetic part $\mathcal{B}$ vanishes and the right-hand side of \eqref{GGrem} reduces to $\frac14\int\dd^2z\,Y'''(\pa_zs)^2$. Consequently, both remainders vanish for the global supersymmetries on such backgrounds. Furthermore, the first term of \eqref{GNrem} integrates to zero for any shear when $n$ is restricted to the global part as well.

The remainders have a simple interpretation. Consider the charges that follow in the bosonic sector from the Holst-type presymplectic potential $\Theta_H=\half\delta\omega_{ab}\,e^ae^b$ \cite{Godazgar:2020kqd}, whose form depends on the choice of the potential in tetrad variables \cite{Oliveri:2020xls}, and which is obtained from the gravitational part of \eqref{Theta} by replacing $\epsilon_{abcd}$ with $\eta_{ac}\eta_{bd}-\eta_{ad}\eta_{bc}$. On the non-radiative backgrounds, these charges are integrable, they do not depend on the mass and angular momentum aspects, and they are given by
\begin{equation}
\tQ_f=-2i\int\dd^2z\,\D\,f\,\mathcal{B}\,,\qquad\tQ_Y=2i\int\dd^2z\,\Big[Y\big(C\pa_{\bz}\bar C-\bar C\pa_{\bz}C\big)-2Y'C\bar C\Big]\,,\label{dual}
\end{equation}
for $Y'''=0$. The first of these is the dual supertranslation charge of \cite{Godazgar:2018qpq,Godazgar:2018dvh,Kol:2019nkc}, which is sensitive only to the magnetic part of the shear. Comparing with \eqref{GNrem} and \eqref{GGrem}, we find that, for $k$, $k_1$ and $k_2$ restricted to the global part and for an arbitrary smooth function $n$,
\begin{equation}
\delta_nQ_k=-\big(Q+i\tQ\big)_{f=-2kn/\D}\,,\qquad\delta_{k_2}Q_{k_1}=-\big(Q+i\tQ\big)_{Y=k_1k_2}\,,\label{selfdual}
\end{equation}
with no remainder, while the barred supersymmetries give the combination $Q-i\tQ$. When $n$ is restricted to the global part as well and the shear is smooth on the whole sphere, the dual supertranslation charge in \eqref{selfdual} vanishes, so that the dual charges appear only for the higher modes of $n$ and in the bracket of two supersymmetries with parameters $k_1$ and $k_2$. Thus, the variations of the unbarred supercharges give the self-dual combination of the BMS charges and their duals, and those of the barred ones give the anti-self-dual combination. As we discuss below, $Q_k$ is not integrable in general, so that this is a statement about the variations of the charges and not yet about a charge algebra. The relations \eqref{selfdual} are the analogue for the BMS charges of the proposal of \cite{Argurio:2008zt,Argurio:2008nb}, where evidence was given that the dual momenta enter the supersymmetry algebra through a complexified Witten-Nester form, although the corresponding term does not have the hermiticity that the standard superalgebra requires, see also \cite{Tomova:2022}. In the present theory, the chiral structure is built into the algebra, since $G_r$ and $\bar G_r$ are the two chiral halves of $Q_+$ and each of them squares to one of the two chiral halves of the Lorentz algebra.

We now turn to the integrability of the charges. We consider the solutions of the linearized field equations around Minkowski space with the fall-offs \eqref{falloff} and with $\pa_uv=\pa_u\bar v=0$, and we hold the functions $k$ and $n$ fixed. On this space, the charge $Q_n$ is integrable, whereas $Q_k$ is not integrable in directions that mix bosonic and fermionic variations. Since the field equations give $X=4\pa_uv$ and $\bar X=4\pa_u\bar v$, as in \eqref{orbit}, the leading gravitino data $X$ and $\bar X$ vanish on this space. Around Minkowski space, the antisymmetrized second variation of $Q_k$, taken as the variation of the shear acting first minus the variation of the leading gravitino data of \eqref{bc} acting first, is
\begin{equation}
4\int\dd^2z\,\Big[\frac{\delta C\,\delta y\,k}{\sqrt\D}+\sqrt\D\,\delta v\,\big(k'\,\delta\bar C-k\,\pa_{\bz}\delta\bar C\big)\Big]\,.\label{obstruction}
\end{equation}
For the variation of the gravitini that is generated by $n$, which is given in \eqref{vacvar}, this becomes $4\int\dd^2z\,\big(k\,\delta\mathcal{B}+k''\,\delta\bar C\big)n$. For $k$ restricted to the global part, this is the right-hand side of \eqref{GNrem} for the shear $\delta C$, and for a general function $k$ the two differ by $4\int\dd^2z\,k''\,\delta\bar C\,n$. In this computation, the supersymmetry with parameter $k$ has to be accompanied by a diffeomorphism and a Lorentz transformation that are bilinear in the fermions and that preserve the Bondi gauge when $\Psi_-$ does not vanish, and the contribution of the diffeomorphism is essential for the equality. The diffeomorphism has the components $\xi^r=\sqrt\D\,w\,k$ and $\xi^z=\D^{3/2}\,v\,k/r$, and the Lorentz transformation is of order $1/r$ and is determined by the conditions on the frame. Hence, \eqref{selfdual} does not establish yet that the dual charges are additional generators of a charge algebra.

We also recall that the closure of the residual symmetries was established on the flat sector, whereas the charges are computed on backgrounds with mass, where we have used the parameters with the same leading terms. The brackets of the supertranslations and of the superrotations with the supercharges $N_{k,s}$ hold at the level of the charges on all the data that we have tested, while those with $G_r$ have been obtained only on special classes of data. Since the two chiral sectors produce $Q\pm i\tQ$ for the same supertranslation, one may consider either restricting to shears without a magnetic part, on which the dual charges vanish, or including the dual supertranslations as independent generators. We have not shown that $Q_k$ becomes integrable in either case. In fact, \eqref{obstruction} does not vanish for a shear without a magnetic part and arbitrary variations of the gravitini, so that the first possibility requires further conditions. For instance, the linearized gravitino equation has a solution with the fall-offs \eqref{falloff} whose leading data are $\delta y=\chi\,\bz^{\,2}/\D^{5/2}$ and $\delta v=0$, with an odd constant $\chi$, and for the shear generated by the supertranslation $t=1/\D$ and a constant $k$, \eqref{obstruction} is then equal to $-\frac{2\pi}{15}\,\chi k$. If the condition $\pa_uv=0$ is lifted, $Q_n$ is not integrable either, since its antisymmetrized second variation then contains the term $4\int\dd^2z\,\delta X\,n\,\delta\bar C/\sqrt\D$, which does not vanish even for $n=1$ and a shear generated by a supertranslation. Whether a modification of the symplectic structure by a Holst-type term makes $Q_k$ integrable is an open question.

Finally, beyond the global part, the superrotations and the supersymmetries $G_r$ have poles on the sphere. For these modes, the total derivatives of order $r$ give contributions from the poles, and the integrals over the sphere can diverge already at order $r^0$, as is the case in \eqref{Schw} for $k=\bz^{\,2}$ and $n=z^2$. Hence, \eqref{superBMS} and \eqref{superBMSbar} should be regarded as the local algebra of the modes, as in \cite{Barnich:2011mi}. The charges exist as integrals over the sphere for the global superrotations and supersymmetries $G_r$ together with smooth $t$, $n$, $\bar n$ and $\lambda$, and for the singular modes they are defined only through their local densities up to total derivatives.

\section{Conclusions}\label{sec:conclusions}

In this paper, we have constructed a four-dimensional supergravity theory that realizes the magnetic super-BMS$_4$ algebra as its asymptotic symmetry algebra at null infinity, which answers the question raised in \cite{Ozkan:2026twisted}. The theory is based on the contracted superalgebra \eqref{flatalgebra}, in which the Majorana supercharge $Q_+$ squares to Lorentz transformations and the translations, the supercharge $Q_-$ and the R-symmetry generator form an abelian ideal. We have shown that this superalgebra is the In\"on\"u-Wigner contraction of the twisted $\cN=2$ AdS$_4$ superalgebra, and equally of the $\cN=2$ de Sitter superalgebra, with respect to the subalgebra $\{M_{\mu\nu},Q_+\}$.

We have presented the Lagrangian \eqref{Lagrangian} of the flat theory together with its field equations and its local supersymmetry transformations \eqref{susy}, and we have shown that it is the value at $\eps=0$ of the family \eqref{Leps}, whose members with $\eps>0$ and $\eps<0$ are the twisted AdS$_4$ and the de Sitter supergravities, respectively. This flat limit exists only for the twisted real form, and for $\eps<0$ the family coincides with the action of \cite{Boulanger:2026} up to the Euler density and an exact form. With the boundary conditions \eqref{bc}, the residual symmetries have the field-dependent parameters \eqref{vacparam} and \eqref{completion}, and their adjusted bracket closes on the algebra \eqref{superBMS} and \eqref{superBMSbar} on the flat sector. We have then computed the surface charges. For smooth parameters they are finite, the bosonic charges are the BMS charges \eqref{BTcharges}, and the brackets of the supercharges on the Schwarzschild background agree with the algebra without any extension. On general non-radiative backgrounds, the variations of the charges of the global supersymmetries give the self-dual and anti-self-dual combinations \eqref{selfdual} of the BMS charges and their duals. Finally, we have shown that the theory is not unitary, since $Q_+$ cannot act non-trivially on a positive-definite Hilbert space, and we have traced this property to the de Sitter parent.

There are a number of directions to pursue following our work. First of all, our analysis of the asymptotic symmetries is restricted to the flat sector, and the charges have been computed on backgrounds without radiation. In the presence of radiation, the boundary connection is no longer flat, the fields acquire subleading tails, and the fluxes of the charges have to be determined. We have verified that the boundary conditions are compatible with a family of radiative solutions, and it would be interesting to establish the algebra and the flux-balance laws in general. Given the signs of the kinetic terms, we expect the fluxes of the graviphoton and of the gravitini to have no definite sign. Second, the status of the dual charges deserves further investigation. The charge of the supersymmetries $G_r$ is not integrable in mixed directions, and it remains to be seen whether a different choice of symplectic structure turns the dual charges into genuine generators, in which case the charge algebra would be an extension of \eqref{superBMS} by the dual supertranslations. Furthermore, the charges of the singular modes rely on a prescription, and it would be useful to test the brackets on the Kerr solution, where the superrotation charges do not vanish. It would also be interesting to compare our results with the boundary theory. The magnetic Carroll multiplets of \cite{Ozkan:2026twisted} realize the global part of the algebra on a three-dimensional Carrollian field theory, and the charges that we have obtained provide the data with which a holographic dictionary could be tested. Finally, we have considered the minimal case of two supercharges. The contraction that we have used requires a real subalgebra that contains the Lorentz generators and half of the supercharges, and it would be interesting to determine which extended twisted superalgebras admit such a subalgebra and what the corresponding supergravities are. We hope to address these questions in the near future.

\section*{Acknowledgments and Use of AI}

M.O. is supported in part by TUBITAK grant 125F471 and Istanbul Technical University Research Fund under grant number TGA-2025-46976. M.O. also acknowledges support from the TUBITAK Incentive Award. M.S.Z. is supported in part by Istanbul Technical University Research Fund under grant numbers TDK-2025-47808 and 2026-49503.

The question addressed in this paper and the plan of the analysis are ours, but most of the explicit work was carried out with artificial intelligence, including GPT-6.3 Astra, Claude Opus 5.5, Claude Fable 5.1 and Claude Fable 5.2. The main results were derived independently with more than one model and then compared. The manuscript was written with Claude Opus 5.5 and Claude Fable 5.2, section by section. The calculations were also verified by the authors, and we take full responsibility for the paper.

\appendix

\section{Conventions and Null Infinity Basis}\label{app:conventions}

We use the mostly plus signature $\eta_{ab}={\rm diag}(-,+,+,+)$ and $\epsilon_{0123}=+1$. The gamma matrices satisfy $\{\G^a,\G^b\}=2\eta^{ab}$, and $\G^{ab}=\half[\G^a,\G^b]$. We use the chiral representation
\begin{equation}
\G^a=\begin{pmatrix}0&\sigma^a\\ \bar\sigma^a&0\end{pmatrix},\qquad\sigma^a=(1,\sigma^i)\,,\qquad\bar\sigma^a=(-1,\sigma^i)\,,
\end{equation}
with
\begin{equation}
\G_5=-i\G^0\G^1\G^2\G^3=\begin{pmatrix}1&0\\0&-1\end{pmatrix},\qquad C=\begin{pmatrix}\varepsilon&0\\0&\varepsilon\end{pmatrix},\qquad\varepsilon=i\sigma_2\,.
\end{equation}
The conjugate of a spinor is $\bar\Psi=\Psi^TC$, and $C\G^aC^{-1}=-(\G^a)^T$. With these choices, $\G_5\G_{ab}=\frac i2\epsilon_{abcd}\G^{cd}$. The Majorana condition is $\Psi^*=i\G^0C\,\Psi$. Odd one-forms commute under the wedge product, while their odd components anticommute. In the charges, products of odd quantities are written in the order in which they appear.

Writing the supercharges in the chiral representation as $Q_\pm=(Q^\pm_{L1},Q^\pm_{L2},Q^\pm_{R1},Q^\pm_{R2})^T$, the fermionic generators of Section \ref{sec:algebra} are defined as
\begin{align}
G_{\frac12}&=i\sqrt2\,Q^+_{R2}\,,&G_{-\frac12}&=-i\sqrt2\,Q^+_{R1}\,,&\bar G_{\frac12}&=i\sqrt2\,Q^+_{L1}\,,&\bar G_{-\frac12}&=i\sqrt2\,Q^+_{L2}\,,\nonumber\\
N_{0,\frac12}&=-i\sqrt2\,Q^-_{L1}\,,&N_{0,-\frac12}&=-i\sqrt2\,Q^-_{L2}\,,&\bar N_{0,\frac12}&=-i\sqrt2\,Q^-_{R2}\,,&\bar N_{0,-\frac12}&=i\sqrt2\,Q^-_{R1}\,,
\end{align}
and $R_{0,0}=-iR$. The corresponding components of the gauge field \eqref{Abms} are related to those of \eqref{gaugefield} by
\begin{equation}
\Psi_+=i\sqrt2\begin{pmatrix}\bar\psi^-\\-\bar\psi^+\\ \psi^+\\ \psi^-\end{pmatrix},\qquad\Psi_-=i\sqrt2\begin{pmatrix}-\nu^-\\ \nu^+\\-\bar\nu^+\\-\bar\nu^-\end{pmatrix},\qquad A=-ia\,.
\end{equation}
The bosonic components are $m^{\pm\pm}=\half(e^0\pm e^3)$, $m^{\pm\mp}=\half(e^1\mp ie^2)$, and $\ell^n$, $\bar\ell^n$ are the components of the spin connection along \eqref{Ldef}, for instance $\ell^0=\omega^{30}-i\omega^{12}$. With the Majorana condition above, the fields satisfy $\bar\psi^s=i(\psi^s)^*$, $\nu^s=i(\bar\nu^s)^*$ and $a^*=-a$.

\section{A Family of Radiative Solutions}\label{app:radiative}

In this appendix, we present a family of exact solutions with radiation in the gravitino sector, and we show that the supersymmetries with parameters $k$ and $\bar k$ preserve the leading boundary conditions on it. Let $\chi$ be a real constant odd parameter, and let $H(u,\bz)$ be an arbitrary function on a stereographic patch with complex conjugate $\bar H(u,z)$. On Minkowski space, with vanishing graviphoton, we consider
\begin{align}
\psi^+&=4\chi\sqrt\D\,\pa_uH\,\dd\bz\,,&\nu^-&=\chi\sqrt\D\,H\,\dd\bz\,,\nonumber\\
\bar\psi^+&=4i\chi\sqrt\D\,\pa_u\bar H\,\dd z\,,&\bar\nu^-&=i\chi\sqrt\D\,\bar H\,\dd z\,,\label{radfamily}
\end{align}
with all other components of the gravitini vanishing. This corresponds to $X=4\chi\sqrt\D\,\pa_uH$ and $v=\chi\sqrt\D\,H$ in \eqref{bc}, so that $\pa_uv=\frac14X$ as in \eqref{orbit}, but $X$ is now allowed to depend on $u$. Since all the fermions are proportional to the same odd parameter, their bilinears vanish, and one can check that $\Ph_-=0$ and $\G_ae^a\Ph_+=0$. Hence, \eqref{radfamily} is an exact solution of the field equations, in which the bosonic fields are those of Minkowski space.

We now act with a supersymmetry with parameters $k=\theta\,\kappa(\bz)$ and $\bar k=i\theta\,\bar\kappa(z)$, where $\theta$ is a second real constant odd parameter and $\kappa$ is an arbitrary function with complex conjugate $\bar\kappa$, using the transformation rules \eqref{susy} and determining the variation of the spin connection from the supertorsion constraint \eqref{torsion}. The parameters are obtained from \eqref{vacparam} by the conjugation with $b$ of \eqref{bconj}, with their full dependence on $r$ and $u$. The variations of the gravitini are the same as at the vacuum, and the variations of the bosonic fields are proportional to $\theta\chi$. In order to restore the radial gauge and the boundary conditions, the transformation has to be accompanied by a diffeomorphism that vanishes at null infinity,
\begin{equation}
\xi^z=-\frac{\D^2\kappa H}{r}\,,\qquad\xi^{\bz}=\frac{\D^2\bar\kappa\bar H}{r}\,,\qquad\xi^u=\xi^r=0\,,
\end{equation}
where we have factored out $\theta\chi$, by a Lorentz transformation that also vanishes at null infinity, and by the field-dependent Lorentz transformation of \eqref{completion}, which here reads $\Lambda^+=-2\D\kappa\,\pa_uH$. With $J=u\,\pa_uH-H$ and
\begin{equation}
\mathcal{S}=z\kappa J-\D\kappa\,\pa_{\bz}H-\D\kappa'\big(u\,\pa_uH+2H\big)\,,
\end{equation}
the variation of the vierbein and of the Lorentz connection in the unbarred sector is given by
\begin{align}
\delta m^{+-}&=\mathcal{S}\,\dd\bz\,,&\delta m^{++}&\ni-\kappa J\,\dd\bz\,,\nonumber\\
\delta m^{--}&=0\,,&\delta\ell^+&=2\pa_u\mathcal{S}\,\dd\bz+\frac{u\,\D\kappa\,\pa_u^2H}{r}\,\dd u\,,
\end{align}
while $\delta\ell^0=\delta\ell^-=0$, and similarly for the barred sector. The graviphoton also transforms, with
\begin{equation}
\delta A=\half\big(\bz\,\bar\kappa-\D\bar\kappa'\big)J\,\dd\bz-\half\big(z\kappa-\D\kappa'\big)\bar J\,\dd z\,,\qquad\bar J=u\,\pa_u\bar H-\bar H\,,
\end{equation}
which has only angular components and is therefore allowed by \eqref{bc}. The first three variations and the first term of the last one are of the form allowed by \eqref{bc}, with a shear $\mathcal{S}$ and the corresponding $T=2\pa_u\mathcal{S}$. The only term that is not of this form is the last one, which is of order $1/r$ and vanishes at the boundary. Thus, the leading boundary conditions are preserved, and the price to pay is a subleading tail in the Lorentz connection, which reflects the fact that the curvature no longer vanishes in the presence of radiation. The variation of the spin connection that follows from \eqref{torsion} contributes a term $2\D\kappa\,\pa_u^2H\,\dd u$ at leading order in $\delta\ell^+$, which is precisely cancelled by the derivative of $\Lambda^+$. In a gauge transformation of the boundary connection alone, this contribution is absent and the same $\Lambda^+$ leaves an uncancelled term at leading order. This shows that the gauge transformations of the boundary connection are not sufficient away from the flat sector, and that the supersymmetry transformations \eqref{susy} have to be used instead.

\section{Bondi Frame and Supersymmetry Parameters}\label{app:bondi}

In this appendix, we give the frame and the subleading terms of the supersymmetry parameters that are used in Section \ref{sec:charges}. With $q=c\bar c$ and $\mathcal{R}=\sqrt{r^2+q}$, the frame of a non-radiative background in the Bondi gauge is
\begin{align}
m^{++}&=e^\beta\Big(\dd r+\half F\,\dd u\Big)\,,& m^{+-}&=\frac{\mathcal{R}}{\D}\big(\dd z-U^z\dd u\big)+\frac{c}{\D}\big(\dd\bz-U^{\bz}\dd u\big)\,,\nonumber\\
m^{--}&=\half e^\beta\,\dd u\,,& m^{-+}&=\frac{\mathcal{R}}{\D}\big(\dd\bz-U^{\bz}\dd u\big)+\frac{\bar c}{\D}\big(\dd z-U^z\dd u\big)\,,
\end{align}
with
\begin{align}
e^\beta&=1-\frac{q}{4r^2}+\ldots\,,& F&=1-\frac{2M}{r}+\ldots\,,\nonumber\\
U^z&=\frac{U}{r^2}+\frac{\mathcal{J}}{r^3}+\ldots\,,& U&=-\frac{\D^2}{2}\pa_zc+\bz\D\,c\,,
\end{align}
and $U^{\bz}=V/r^2+\bar{\mathcal{J}}/r^3+\ldots$ with $V$ the complex conjugate of $U$. Here, $c$ is related to the shear of Section \ref{sec:asymptotic} by $C=c/\D$, and the coefficient $\mathcal{J}$ determines the angular momentum aspect through $N_{\bz}=-(3\mathcal{J}+4cV)/\D^2$. This corresponds to the definition of \cite{Barnich:2011mi}, in which the subleading term of $g_{uA}$ is $\frac{2}{3r}\big(N_A+\frac14C_{AB}D_CC^{CB}\big)$. Solving the radial equations for the parameters on this background at $u=0$, we obtain
\begin{align}
\eta^-&=\frac{k}{\sqrt\D}\Big(1-\frac{q}{8r^2}\Big)+\ldots\,,\nonumber\\
\eta^+&=\eta^+_0-\frac{2U}{\D\,r}\frac{k}{\sqrt\D}+\frac{h_k}{r^2}+\ldots\,,\nonumber\\
\zeta^-&=\frac{n}{\sqrt\D}\Big(1-\frac{q}{8r^2}\Big)+\ldots\,,\nonumber\\
\zeta^+&=-\frac r2\frac{k}{\sqrt\D}-\sqrt\D\,\pa_zn+\frac{\bz\,n}{\sqrt\D}+\frac1r\Big(-\frac{2Vn}{\D^{3/2}}-\frac{5q}{16}\frac{k}{\sqrt\D}\Big)+\ldots\,,
\end{align}
where $\eta^+_0=-\sqrt\D\,k'+zk/\sqrt\D$ and
\begin{equation}
h_k=\frac q8\,\eta^+_0-\Big(\frac\D8\pa_{\bz}q+\frac{3\mathcal{J}}{2\D}+\frac{Vc}{\D}\Big)\frac{k}{\sqrt\D}\,.
\end{equation}
The coefficient $h_k$ contains the angular momentum aspect, and it is needed in order to obtain the correct finite part of the bracket of two supersymmetries with parameters $k_1$ and $k_2$.

\end{document}